\documentclass[acmsmall,screen]{acmart}
\usepackage{subfigure}
\usepackage{multirow}
\usepackage{hyperref}
\usepackage{makecell}
\usepackage{algorithm}
\usepackage{algorithmic}
\usepackage{amsmath}
\usepackage{lettrine}
\usepackage{tcolorbox}
\tcbuselibrary{breakable} 
\usepackage{xcolor}
\usepackage{soul}  
\usepackage{pifont}
\usepackage{booktabs}
\usepackage{tabularx}
\usepackage{array}

\usepackage[pagewise]{lineno}
 \rightlinenumbers

\AtBeginDocument{%
  }

\newcommand{\TGen}{LLMUS-TGen}

\setcopyright{acmlicensed}
\copyrightyear{2025}
\acmYear{2025}
\acmDOI{0000000.0000000}

\acmVolume{77}
\acmNumber{77}
\acmArticle{777}
\acmMonth{04}

\begin{document}

\title{LLMUS-TGen: LLM-Assisted Abstract Test Case Generation from User Stories via Use-Case and CFG Modeling}

\author{Zhenzhen Yang}
\email{3240002362@student.must.edu.mo}
\orcid{0009-0009-9358-7675}
\affiliation{
  \institution{School of Computer Science and Engineering, Macau University of Science and Technology}
  \city{Macau SAR}
  \postcode{999078}
  \country{China}  
}
\affiliation{
  \institution{School of Artificial Intelligence, Zhejiang Polytechnic University of Mechanical and Electrical Engineering}
  \city{Hangzhou}
  \state{Zhejiang}
  \postcode{310053}
  \country{China}
}

\author{Tao Li}
\orcid{0009-0001-7413-9692}
\email{abelli@buaa.edu.cn}
\affiliation{
  \institution{School of Artificial Intelligence (Institute of Artificial Intelligence), Beihang University}
  \city{Beijing}
  \postcode{100191}
  \country{China}
}

\author{Chenhui Cui}
\orcid{0009-0004-8746-316X}
\email{3230002105@student.must.edu.mo}
\affiliation{
  \institution{School of Computer Science and Engineering, Macau University of Science and Technology}
  \city{Macau SAR}
  \postcode{999078}
  \country{China}
}
\affiliation{
  \institution{Department of Electrical and Computer Engineering, University of Alberta}
  \city{Edmonton}
  \state{Alberta}
  \postcode{T6G 2R3}
  \country{Canada}
}

\author{Sida Deng}
\email{3220002511@student.must.edu.mo}
\orcid{0009-0006-2819-3862}
\affiliation{
  \institution{School of Computer Science and Engineering, Macau University of Science and Technology}
  \city{Macao SAR}
  \country{China}
  \postcode{999078}
}

\author{Rubing Huang}
\authornote{Corresponding author}
\email{rbhuang@must.edu.mo}
\orcid{0000-0002-1769-6126}
\affiliation{
  \institution{School of Computer Science and Engineering, Macau University of Science and Technology}
  \city{Macau SAR}
  \postcode{999078}
  \country{China}
}
\affiliation{
  \institution{Macau University of Science and Technology Zhuhai MUST Science and Technology Research Institute}
  \city{Zhuhai}
  \state{Guangdong}
  \postcode{519099}
  \country{China}  
}

\author{Shikai Guo}
\email{shikai.guo@dlmu.edu.cn}
\orcid{0000-0002-8554-6365}
\affiliation{
  \institution{School of Information Science and Technology, Dalian Maritime University}
  \city{Dalian}
  \state{Liaoning}
  \postcode{116026}
   \country{China}   
}

\author{Nan Niu}
\email{nan.niu@unf.edu}
\orcid{0000-0001-5566-2368}
\affiliation{
  \institution{School of Computing, University of North Florida}
  \city{Jacksonville}
  \state{FL}
  \country{USA}
  \postcode{32224}
}

\author{Tsong Yueh Chen}
\email{tychen@swin.edu.au}
\orcid{0000-0003-3578-0994}
\affiliation{
  \institution{Department of Computing Technologies, Swinburne University of Technology}
  \postcode{3122}
  \city{Melbourne}
  \state{Victoria}
  \country{Australia}
}

\renewcommand{\shortauthors}{Yang et al.}

\begin{abstract} 
\textit{Large Language Models} (LLMs) can generate test cases directly from natural language requirements, but the generated test cases may cover only parts of a business process, include plausible behaviors not supported by the requirements, and vary across repeated runs. 
Agile development has made user stories a common way to represent functional requirements. 
However, user stories and their \textit{Acceptance Criteria} (ACs) do not explicitly capture the behavioral structure underlying the specified requirements, which is needed to support systematic test generation.
We present \TGen\/, an LLM-assisted approach to requirements-based test generation that introduces an explicit use-case modeling layer between user stories and abstract test cases. 
Given a user story and its ACs, an LLM constructs goal-oriented use cases, which a rule-based validator checks with a bounded retry mechanism. 
Validated use cases are then parsed deterministically into behavioral \textit{Control-Flow Graphs} (CFGs), from which execution paths are derived. 
Finally, an LLM generates one or more abstract test cases conditioned on each path, providing an explicit behavioral context for generation.
We evaluate \TGen\/ on 60 user stories and their associated ACs from six application domains, comparing it with AutoUAT and LLM-Direct using three LLMs. 
A rubric-based LLM-as-a-judge protocol provides artifact-level judgments from which reference-test coverage, fragmentation, and requirement-unsupported behavior rates are computed deterministically. 
We assess the stability of generated test suites across repeated runs in terms of output size and semantic consistency.
Averaged across the three LLMs, \TGen\/ generates fewer test cases per story (4.52 versus 22.59 for AutoUAT and 10.07 for LLM-Direct), with a lower fragmentation factor (1.44 versus 5.59 and 2.76) and a lower requirement-unsupported rate (6.94\% versus 31.18\% and 29.32\%). 
It also shows more stable output sizes and higher semantic stability across repeated runs. 
However, reference-test coverage is lower (88.20\% versus 98.03\% and 96.50\%) than that of the baselines. 
These findings indicate that explicit behavioral modeling improves test-suite compactness, stability, and requirement alignment, while trading off some reference-test coverage.
 
\end{abstract}



\received{29 November 2026}

\maketitle
\section{Introduction}
Software testing is an essential part of the \textit{Software Development Life Cycle} (SDLC)~\cite{abrahao2025software,wang2026requirements}, not merely a phase performed after implementation~\cite{graham2006foundations, trong2026business}.
Effective testing not only checks whether implemented functionality behaves as expected but also assesses whether software systems satisfy user needs and business requirements~\cite{milchevski2025multi}. 
A key activity in software testing is designing test cases that specify the inputs, execution conditions, and expected outcomes~\cite{yang2025requirements}. 
As software systems grow in scale and complexity~\cite{celik2025review}, automating test case generation becomes increasingly important to reduce manual effort and improve testing efficiency~\cite{yang2025requirements}.

\textit{Large Language Models} (LLMs) have demonstrated considerable potential in supporting various software engineering tasks, including software testing~\cite{wang2024software,yin2024leveraging}. 
However, much of the existing research on LLM-based testing has focused on code-based test generation, particularly unit test generation~\cite{augusto2024software,stennett2026sakura}. 
Although unit tests can detect defects in individual program units, they provide limited evidence of whether the system as a whole satisfies its high-level business requirements~\cite{masuda2026ai}. 
\textit{Requirements-Based Test Generation} (RBTG), in contrast, derives test cases from requirement artifacts to assess whether the implemented system meets specified requirements and exhibits the intended behaviors~\cite{ferreira2025acceptance}. 
Because software requirements are often expressed in \textit{Natural Language} (NL), traditional RBTG approaches often rely on structured requirement representations or predefined models as inputs~\cite{yang2025requirements}.
This dependency limits their applicability to informal, unstructured, and frequently evolving NL requirements. 
LLMs offer an opportunity to address this limitation by leveraging their ability to understand and process free-form NL~\cite{celik2025review}, thereby reducing the reliance on predefined requirement representations and enabling more automated test case generation directly from requirement artifacts.

Recent studies have explored LLM-based approaches for generating test cases from NL requirements~\cite{yin2024leveraging,karpurapu2024comprehensive,mollah2023user,liu2025ucd}. 
Prompting-based methods use zero-shot or few-shot instructions to generate test cases directly from requirement text~\cite{yin2024leveraging,karpurapu2024comprehensive}. 
Some approaches use intermediate artifacts, such as \textit{Cause-Effect Graphs} (CEGs)~\cite{fischbach2020specmate} and use-case scenarios~\cite{gilson2020generating}, to structure test generation.
More recently, researchers have explored LLM-based multi-agent workflows to support iterative collaboration in test generation~\cite{masuda2026ai, han2026sweskills}.
Despite these advances, several limitations remain. 
First, LLMs may generate plausible but requirement-unsupported behaviors, weakening the alignment between generated test cases and intended system behavior~\cite{yang2025llmcfg}.
Second, LLMs may struggle to represent complex business processes involving conditional branches and exception flows, particularly without explicit algorithmic guidance or testing constraints~\cite{augusto2024software,trong2026business}. 
Third, direct generation may produce test cases with inconsistent scenario granularity, fragmenting coherent business scenarios across multiple test cases and hence duplicating setup steps~\cite{trong2026business}. 
Intermediate representations make behavioral structures more explicit, but often assume well-structured requirements or relatively simple user stories, limiting their ability to identify and preserve multiple related scenarios in complex requirements~\cite{fischbach2020specmate,gilson2020generating}.
Multi-agent workflows support iterative refinement but may incur additional computational overhead~\cite{han2026sweskills,trong2026business}. However, they do not necessarily address the need for explicit behavioral modeling.

In this work, we focus on user stories with \textit{Acceptance Criteria} (ACs), a common form of functional requirements in agile development~\cite{schon2017agile, pandit2015agileuat}. 
A user story describes a user goal, while its ACs specify the conditions for determining whether that goal has been achieved~\cite{fischbach2020specmate}.  
Well-formed user stories are intended to be concise and focused on a single user goal~\cite{cohn2004user}. 
Nevertheless, one story may still describe multiple related behavioral flows whose boundaries are not explicit.
Moreover, although user stories and ACs specify functional requirements, they do not explicitly represent the behavioral structure needed for systematic test generation.

To address these limitations, we propose \TGen\/, an LLM-assisted approach that generates abstract test cases from user stories through explicit use-case construction and deterministic behavioral CFG modeling.
Our prior work, LLMCFG-TGen~\cite{yang2025llmcfg}, demonstrated the feasibility of using CFGs derived from existing use cases to support path-based test generation. 
Building on this work, \TGen\/ extends path-based test generation to informal agile requirements by integrating LLM-based use case construction with programmatic CFG construction and deterministic path derivation. 
This design aims to reduce scenario fragmentation and requirement-unsupported behaviors while making behavioral modeling and path derivation more deterministic.

The proposed approach consists of three main stages:
\begin{itemize}
\item[(1)] \textbf{LLM-Based Use Case Construction.} 
An LLM first analyzes the user story and its ACs to identify the underlying user goals and then constructs one or more structured use cases accordingly.
Each use case represents a distinct user goal and contains a main flow and applicable alternative flows. 
A rule-based validator checks the structural completeness of the generated use cases and triggers a bounded retry if validation fails.

\item[(2)] \textbf{CFG Construction and Path Derivation.} 
Each structured use case is parsed deterministically into a behavioral CFG that represents its main flow and alternative flows. 
Execution paths are then derived from the CFG. 
Each path captures a possible execution sequence in the use case and provides the structural context for subsequent test generation.

\item[(3)] \textbf{Path-Conditioned Test Case Generation.} Abstract test cases are generated from the derived execution paths. 
Each test case is grounded in a single business scenario and derived from a single path. 
A path typically yields one test case but may be split into multiple test cases when it contains multiple independent testing objectives.

\end{itemize}

The main contributions of this work are summarized as follows:
\begin{enumerate}

\item We propose \TGen\/, an LLM-based RBTG approach that introduces an explicit use-case modeling layer between user stories and abstract test cases. 
Unlike prior approaches that assume structured use cases are already available, \TGen\/ constructs goal-oriented use cases directly from informal user stories and their associated ACs. 
This intermediate representation supports programmatic CFG construction and path derivation, making behavioral modeling more deterministic.

\item We develop a systematic evaluation framework for LLM-based test case generation that combines rubric-based LLM assessment with repeated-run stability analysis. 
The rubric guides an LLM evaluator in assessing reference-test mapping, requirement support, and the acceptability of unsupported content. 
These artifact-level judgments are then aggregated deterministically to calculate reference-test coverage, fragmentation, and the requirement-unsupported behavior rate. 
Across repeated runs, output-size stability is assessed using entropy, mode probability, and population standard deviation, while semantic stability is measured based on pairwise semantic similarity.

\item We conduct a multi-model empirical study using 60 user stories and their associated ACs from six application domains. 
We compare \TGen\/ with AutoUAT and LLM-Direct across three LLMs, evaluating reference-test coverage, fragmentation, requirement-unsupported behavior, output stability, and generation cost. 
The results show that \TGen\/ produces fewer and less fragmented test cases, generates fewer requirement-unsupported behaviors, and achieves more stable outputs under the evaluated metrics. 

\end{enumerate}

The rest of this paper is structured as follows.
Section~\ref{sec:backgroundandrelatedwork} introduces the background to the proposed approach and reviews related work.  
Section~\ref{sec:approach} describes the methodology in detail.  
Section~\ref{sec:experimentalsetup} outlines the experimental setup.  
The results of the experiments and the threats to validity are in
Section~\ref{sec:experimentalresults}.  
Section~\ref{sec:discussion} discusses the approach's strengths and limitations.
Finally, Section~\ref{sec:conclusion} concludes the paper and discusses some potential future work.

\section{Background and Related Work
\label{sec:backgroundandrelatedwork}}
This section provides the background and reviews related work to motivate our approach to RBTG.
We first introduce user stories and use cases as two common representations of software requirements, highlighting their behavioral characteristics relevant to test generation.
We then contrast code-based and requirements-based test generation to clarify the scope of this work, and review existing LLM-based approaches for RBTG, focusing on their capabilities and limitations.

\subsection{User Story and Use Case}

User stories and use cases are two widely used approaches for representing software requirements. 
They describe system functionality from different perspectives, with user stories emphasizing user goals and use cases focusing on interactions between external actors and the system \cite{ford2019will}. 

\textbf{User Story.}
User stories are commonly used in agile software development to describe requirements from the user's perspective \cite{wang2014role}.
A typical user story follows the template ``As a <type of user>, I want <goal>, so that <some reason>'' \cite{cohn2004user}, which is widely used in practice \cite{lucassen2016use}.
This format provides a concise description of a desired system function and helps stakeholders communicate user needs and business value.
Good user stories are generally expected to follow several principles, such as being independent, focused, and small \cite{manzoni2025exploring, lucassen2015forging}.
However, these principles describe desirable properties rather than strict rules.
In practice, user stories can vary considerably in their structure, level of detail, and functional scope, including the number of operations or scenarios they describe.

More importantly, user stories typically describe \emph{what users want to accomplish} rather than \emph{how the system behaves} during interactions.
They often do not explicitly specify the sequence of user actions, system responses, alternative flows, or execution paths required to achieve the goal \cite{pinciroli2024not, wautelet2016bridging}.
This lack of behavioral detail limits the direct use of user stories in tasks that require explicit representations of system behavior, such as automated test case generation.

To make user stories more precise and verifiable, ACs are often associated with them \cite{barraood2021comparison}.
ACs define the conditions that a system must satisfy for a user story to be considered complete \cite{fischbach2020specmate}.
They therefore provide useful information about expected outcomes and validation conditions.
However, ACs mainly specify \emph{what} should hold rather than the complete sequence of interactions through which the expected behavior is achieved.
Thus, even when a user story is accompanied by ACs, the requirement may still lack an explicit behavioral representation of the system.

We distinguish three patterns of user story organization based on the behaviors they describe and the relationships among their functional goals.
Table~\ref{tab:userstory_classification} presents illustrative examples of these patterns.

\begin{itemize}
    \item \textbf{Single-Behavior User Story:}
    A user story that describes one well-defined functional behavior, such as viewing an account balance.
    Its behavioral scope is relatively self-contained, making its intent and expected outcome easier to capture during modeling and test derivation.

    \item \textbf{Goal-Shared User Stories:} 
    Multiple user stories that contribute to the same high-level functional goal while specifying different requirements or constraints, such as requiring a valid email address and a unique username for account creation.
    Each story captures a distinct condition or aspect of that shared goal without requiring cross-story merging.

    \item \textbf{Multi-Behavior User Story:} 
    A single user story that describes multiple distinct functional behaviors, such as modifying or canceling a reservation.
    Because distinct behaviors are bundled into one narrative, treating them as a single undifferentiated flow can obscure individual scenarios and complicate test coverage.
\end{itemize}

\begin{table}[ht]
    \centering
    \footnotesize
    \caption{Examples of User Stories and Their Classifications}
    \label{tab:userstory_classification}
    \resizebox{\textwidth}{!}{
    \begin{tabular}{c|p{0.7\textwidth}|p{0.3\textwidth}}
        \hline
        \textbf{ID} & \textbf{Examples} & \textbf{Classification} \\
        \hline
        \multirow{3}{*}{1} 
        & \textit{As a user, I want to be able to easily \textbf{book a parking spot and receive confirmation} of my reservation. }
        \newline Acceptance Criteria: 
        \newline 1. The booking process should be easy to follow and include clear instructions for entering my personal and payment information. 
        \newline 2. ... 
        & \textbf{Single-Behavior User Story} \newline 
        Key behavior: book a parking spot and then receive confirmation \\
        \hline
        \multirow{5}{*}{2} 
        & \textit{As a user, I want to \textbf{create a new social media account} using my email address. }
        \newline Acceptance Criteria: 
        \newline 1. User must enter a valid email address. 
        \newline 2. ... 
        \newline 
        \newline \textit{As a user, I want to \textbf{create a social media account} with a unique username. }
        \newline Acceptance Criteria: 
        \newline 1. User must choose a unique username that is not already taken. 
        \newline 2. ... 
        & \textbf{Goal-Shared User Stories} \newline 
        Shared goal: create a new social media account \\
        \hline
        \multirow{2}{*}{3} 
        & \textit{As a user, I want to be able to \textbf{modify} or \textbf{cancel} my parking spot reservation if needed.} 
        \newline Acceptance Criteria: 
        \newline 1. The website should allow me to modify or cancel my reservation easily from my account dashboard. 
        \newline 2. ... 
        & \textbf{Multi-Behavior User Story} \newline 
        Multiple goals: modify or cancel a reservation \\
        \hline
    \end{tabular}}
\end{table}

\textbf{Use Case.}
Use cases provide a more structured representation of system behavior by describing interactions between external actors and the system \cite{wang2020automatic}.
A use case describes a sequence of interactions between an actor and the system to achieve a particular goal, together with the corresponding system responses \cite{cockburn2008writing, wang2020automatic}.
Common use case templates, such as Cockburn's format \cite{cockburn2008writing, tiwari2020use}, organize behaviors into a main flow and alternative flows, making different possible interaction flows explicit.
Such behavioral descriptions provide a suitable basis for deriving test cases.

In this work, we transform user stories with ACs into structured use cases, introducing an intermediate behavioral representation between requirements and test cases.
These use cases preserve the user goals and acceptance criteria specified in the original requirements while structuring system behavior into coherent interaction flows.
This structure provides a basis for automated test case generation.

\subsection{Code-Based and Requirements-Based Test Generation}

Automated test generation can be studied from different sources of behavioral information.
A common distinction is between code-based and requirements-based test generation~\cite{tahat2001requirement}.
Code-based approaches derive tests from implementation artifacts, such as source code and program structure, and are commonly associated with white-box testing, where internal program information is available for test design.
In contrast, RBTG derives tests from software requirements and is commonly associated with black-box testing, where test design is based on specified requirements and externally observable behavior~\cite{trong2026business, yang2025requirements}.
Consequently, the two paradigms target fundamentally different behavioral perspectives: Code-based approaches verify implemented behavior, whereas RBTG validates behavior specified by requirements.

\textbf{Code-based test generation.}
Code-based approaches derive test cases from program artifacts by exploring possible execution behaviors~\cite{ammann2017introduction}.
Representative techniques include search-based test generation~\cite{mcminn2004search}, symbolic execution~\cite{xiao2013characteristic}, and random testing~\cite{pacheco2007feedback}.
Since code-based test cases are typically executable, their quality is often evaluated using execution-based criteria.
These include structural coverage, such as statement, branch, and path coverage, and fault-detection effectiveness, which measures their ability to detect implementation-level defects~\cite{ammann2017introduction}.

\textbf{Requirements-based test generation.}
RBTG derives test cases from software requirements rather than program implementations~\cite{yang2025requirements}.
Its goal is to assess whether system behavior satisfies the specified requirements~\cite{pan2025requirements}.
Existing RBTG studies have considered various representations of requirements, including NL requirements, semi-formal specifications, and requirement models~\cite{yang2025requirements}.
NL requirements are particularly common because they are readable and accessible to different stakeholders.
However, they may not provide sufficient behavioral information to generate systematic tests.
As a result, many RBTG approaches introduce intermediate representations, such as UML models, to make behavioral information more explicit and precise before generating test cases~\cite{yang2025requirements}.
This process may require additional modeling effort and domain knowledge, especially when requirements vary in structure and level of detail.

RBTG commonly produces abstract test cases that describe user goals, interaction sequences, and expected system responses~\cite{yang2025requirements}.
These test cases are largely independent of specific implementations and can be further refined into executable test scripts when implementation-specific information, such as source code, user interface elements, or API specifications, becomes available~\cite{qi2018generating, stennett2026sakura}.
In this study, we focus on requirement-level abstract test case generation without relying on implementation-specific information.

\subsection{LLM-Based Approaches for RBTG}

The generation of high-level test cases from requirements, such as system and acceptance test cases, traditionally relies heavily on manual effort, which is time-consuming and may result in incomplete coverage of requirements~\cite{masuda2026generating}.
Since both software requirements and high-level test cases are commonly expressed in NL, LLMs offer opportunities to automate this process~\cite{masuda2026generating,yin2024leveraging}. 
Early studies explored prompt-based generation of test-related artifacts directly from NL requirements.  
\citet{rahman2024automated} used GPT-4 to generate user stories and associated test-case specifications from requirement documents, whereas~\citet{hasan2025automatic} investigated fine-tuned LLMs for generating test cases directly from user stories. 
In the context of \textit{Behavior-Driven Development} (BDD), other work has focused on generating Gherkin acceptance test scenarios from user stories and their associated ACs~\cite{ferreira2025acceptance} or using BDD best practices to guide acceptance test generation~\cite{karpurapu2024comprehensive}. 
These studies demonstrate the potential of LLMs to generate diverse test-related artifacts directly from NL requirements.

Some studies decompose the generation process into multiple stages to provide more focused guidance. 
An empirical study~\cite{yin2024leveraging} found that deriving test scenarios from user stories before generating test cases improved generation quality compared with direct generation. 
However, the LLM had difficulty following all intermediate guidance when many scenarios were included in a single prompt.  
Similarly, \citet{augusto2024software} adopted a staged process that separates test scenario generation from subsequent test script generation. 
ScenarioLLM~\cite{chen2026requirements} combines hierarchical scenario extraction with structured Chain-of-Thought (CoT) reasoning to analyze system states, boundary conditions, and exception flows before generating test scripts. 
Although these strategies provide more focused guidance, scenario decomposition alone does not necessarily establish explicit control-flow relationships among behaviors in a form suitable for programmatic analysis.

A related line of work introduces explicit intermediate representations to support test generation. 
For example, \citet{trong2026business} constructed business process models and UI behavior models by combining textual requirements with sequential system screens. 
Similarly, \citet{milchevski2025multi} used intermediate structures, including CFGs and scenario decomposition, to organize requirement-related behaviors before generating test artifacts. 
These representations make behavioral elements and their relationships more explicit. 
However, these approaches require additional system information beyond textual requirements, such as UI screens, to construct these representations.
Such information may not be available during the early stages of agile development, when requirements are documented before the corresponding user interfaces or system behaviors have been developed.

Despite this progress, several issues remain in LLM-based RBTG.  
First, requirement alignment remains a concern, as generated test cases may contain behaviors that are neither explicitly specified nor directly implied by the requirements. 
One empirical study reported that 25\% of AI-generated test cases contained fictional or incorrect elements, while 62.5\% were considered invalid due to inaccurate outputs~\cite{setiani2025quality}. 
Second, representing complex business processes remains challenging, particularly when they involve conditional branches and exception flows~\cite{augusto2024software}. 
Without explicit algorithmic guidance or testing constraints, LLM-based generation may overlook such behaviors~\cite{trong2026business}.
Third, generated test suites may contain redundant behaviors, repeated steps, or insufficient coverage of relevant input conditions~\cite{hasan2025automatic}. 
Evaluation also warrants further attention.
For example, \citet{yin2024leveraging} and \citet{ferreira2025acceptance} relied on human judgment to assess generated test artifacts, whereas systematic evaluation of requirement alignment and test suite quality remains limited.
These challenges motivate a structured approach that connects NL requirements with explicit behavioral representations and controlled test generation. 
We propose \TGen\/, which first uses an LLM to construct structured use cases from user stories and their associated ACs, then programmatically builds CFGs from these use cases to derive execution paths, and finally uses an LLM to generate abstract test cases along the derived paths.

\section{Approach}
\label{sec:approach}
This section presents \TGen\/, which transforms user stories and their ACs into abstract test cases through three stages: LLM-based use case construction, CFG construction and path derivation, and path-conditioned test case generation.

\subsection{Overview}
\label{sec:overview}
\begin{figure}
  \centering
  \includegraphics[width=\linewidth]{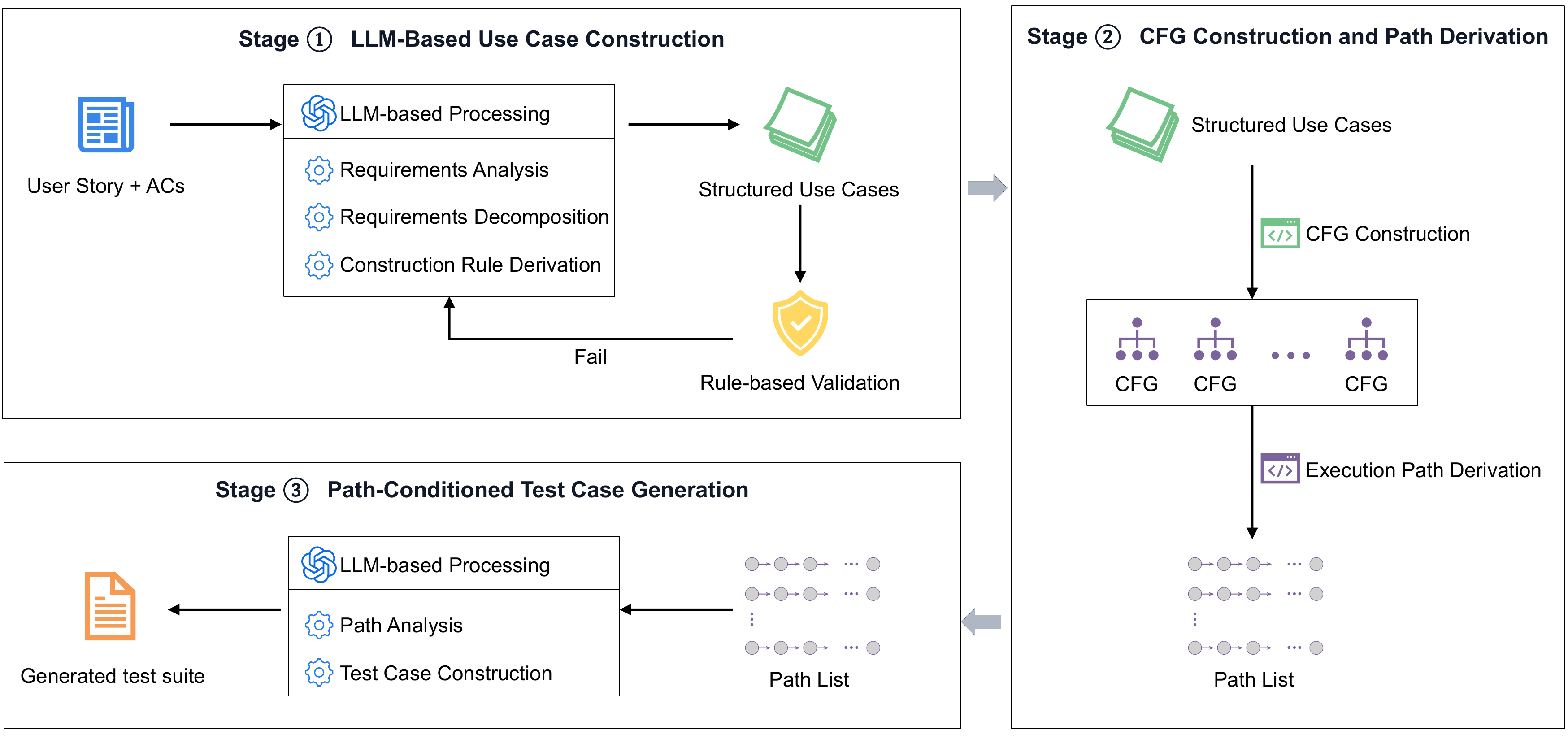}
  \caption{Overview of the proposed approach, \TGen\/.}
  \Description{Overview of the proposed approach.}
  \label{fig:overview_approach}
\end{figure}

As illustrated in Figure~\ref{fig:overview_approach}, \TGen\/ consists of three stages.
First, an LLM analyzes the user story and its ACs to identify distinct scenarios and construct structured use cases, which are then validated against predefined rules.
Second, a programmatic process constructs a behavioral CFG from each validated use case and derives paths through the CFG.
Finally, an LLM generates abstract test cases based on the derived paths.
The use cases, behavioral CFGs, and derived paths serve as intermediate representations that bridge the original requirements and the generated test cases.
The following subsections describe each stage in detail.

\subsection{Stage 1: LLM-Based Use Case Construction}
\label{sec:step1}

Stage~1 transforms a user story and its ACs into one or more structured use cases.
The LLM first identifies the distinct user goals implied by the requirements and constructs a separate use case for each goal.
Each use case specifies its actor, preconditions, trigger, main flow, and alternative flows.
The five components of the Stage~1 prompt and their behavioral constraints are summarized in Table~\ref{tab:stage1_prompt}. 
A rule-based validator then checks the generated use cases against predefined structural and traceability constraints. 
It aggregates all detected violations and determines an overall PASS/FAIL status for the Stage~1 output.

\begin{table*}[t]
\centering
\caption{Overview of the Stage~1 prompt design for structured use
case construction.}
\label{tab:stage1_prompt}
\small
\renewcommand{\arraystretch}{1.25}
\begin{tabularx}{\textwidth}{@{}%
  >{\raggedright\arraybackslash}p{0.23\textwidth}%
  >{\raggedright\arraybackslash}X%
  @{}}
\toprule
\textbf{Prompt component} & \textbf{Specified behavior} \\
\midrule

Goal and use-case decomposition &
Identify distinct user goals implied by the user story and its ACs,
and construct a separate use case for each goal, rather than
splitting use cases by UI steps or individual validation checks. \\

Main flow construction &
Represent the successful interaction for each use case as a
sequence of atomic \textit{Action}$\rightarrow$\textit{Response}
pairs. Allow only necessary bridging actions and prohibit
functionality unsupported by the requirements. \\

Alternative flow selection &
Include alternative flows only for conditions supported by the
requirements, such as explicit conditions, business or data
anomalies, and natural flow boundaries. Exclude alternative flows 
triggered by failures in the quality attributes of system outputs, 
as well as generic technical failures and unspecified cancellation behavior. \\

Traceability anchoring &
Associate requirement-constrained main-flow steps with AC references
(\texttt{[Ref: AC\#]}). Associate each alternative flow with an AC
reference and exactly one existing main-flow step
(\texttt{[Step X]}). \\

Output contract &
Require each use case to follow a fixed, machine-parseable schema
including the required use-case attributes, main-flow and
alternative-flow sections, and traceability references. The output
must contain neither internal reasoning nor explanatory commentary. \\

\bottomrule
\end{tabularx}
\end{table*}

\subsubsection{Requirements Analysis and Use Case Structuring}
\label{sec:requirement_analysis}

As shown in Table~\ref{tab:userstory_classification}, user stories exhibit different patterns in how their business goals are expressed. 
Some describe a single behavior, some share a common goal across multiple user stories, and others involve multiple distinct goals.
Given a user story and its ACs, the LLM analyzes the requirements to identify the user goals, business operations, constraints, and expected system behavior.
Each distinct user goal is then represented as a separate use case.
For example, booking a reservation and receiving its confirmation are sequential operations that jointly accomplish the same goal and therefore belong to the same booking use case.
In contrast, modifying and canceling a reservation represent distinct user goals and are modeled as separate use cases.

\begin{figure}[h]
    \centering
    \includegraphics[width=\linewidth]{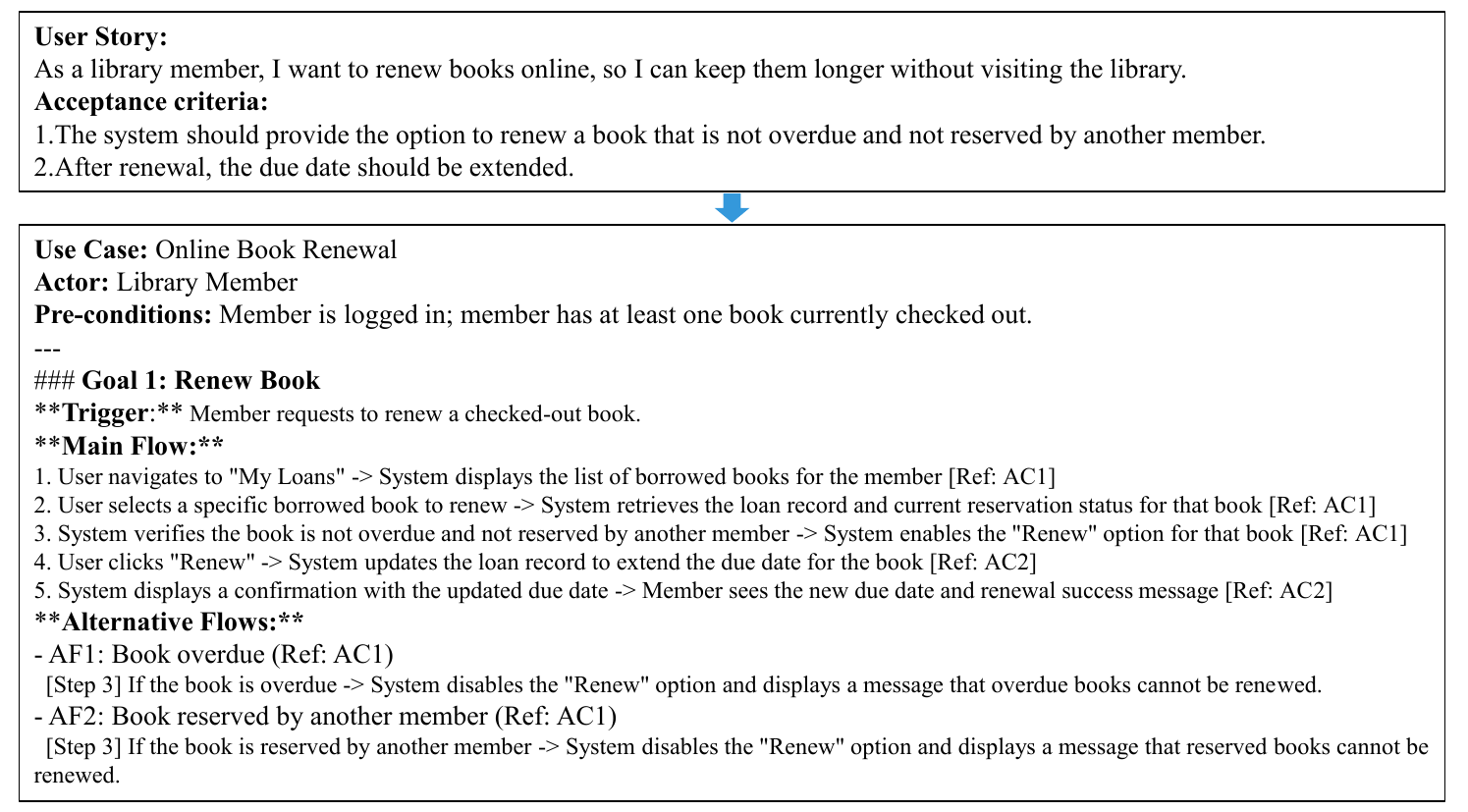}
    \caption{Example of a user story with its ACs and the corresponding structured use case.} 
    \Description{An example showing a user story and its ACs alongside the corresponding structured use case.}
    \label{fig:exampleforustouc}
\end{figure}

As illustrated in Figure~\ref{fig:exampleforustouc}, each use case consists of one main flow and zero or more alternative flows, depending on the requirements. 
The main flow describes the normal sequence of operations that achieves the user goal.
Alternative flows capture requirement-supported deviations that lead to different business outcomes for the same goal, such as an overdue booking or an unavailable reservation.
Sequential operations required to complete the main flow remain within the same use case.
UI interactions, business-rule evaluations, and intermediate system operations do not constitute new use cases on their own.
An alternative flow is introduced only when the requirements specify a different condition or business outcome for the same goal.

The construction rules further ensure that the main flow reaches the stated user goal.
When the ACs describe only preparatory actions (such as configuration or setup), the main flow is extended with the minimal follow-up steps needed to fulfill the stated user goal, provided those steps follow directly from the user story and ACs.
For example, if a user configures reservation notifications, the main flow may include the subsequent steps needed to complete the notification-related task.
In all cases, the LLM must not introduce additional functionality that is neither specified nor directly implied by the requirements.

Table~\ref{tab:stage1_prompt} summarizes the five main design components of the prompt and their specified behaviors.
These components guide the LLM in constructing use cases while constraining the generated flows to requirement-supported scenarios.

\subsubsection{Use Case Construction and Traceability}
\label{sec:use_case_generation}

Each structured use case follows a predefined schema that specifies its primary actor, preconditions, main flow, and applicable alternative flows.
The main flow describes the successful sequence of user-system interactions required to achieve the use case goal, with each step kept atomic in the form \textit{Action $\rightarrow$ Response}.
Alternative flows branch from specific main-flow steps when the requirements specify an alternative condition or business outcome.
The LLM may add minimal steps needed to complete the main flow or connect requirement-supported operations, but it must not introduce functionality beyond what is specified or directly implied by the requirements.

Figure~\ref{fig:exampleforustouc} illustrates an example transformation from a user story and its ACs to a structured use case, showing how AC references are attached to main-flow steps and how alternative flows are anchored to specific steps.
The LLM generates this structure using a fixed prompt that specifies the output schema and traceability annotations.
Main-flow steps that correspond to an AC carry the corresponding reference using the notation \texttt{[Ref: AC\_i]}, whereas each alternative flow carries a \texttt{[Step X]} anchor identifying the main-flow step from which it branches.
The AC reference indicates which requirement supports the behavior represented by the step, while the step anchor links the alternative flow to the corresponding main-flow step.

\subsubsection{Rule-Based Structural Validation}
\label{sec:use_case_validation}

The generated use cases are verified by a deterministic rule-based validator before further processing. 
It determines whether each use case is sufficiently well-formed for CFG construction and path derivation.
The validator checks each generated use case for the following properties:
\begin{itemize}
    \item \textbf{Structural completeness:}
	At least one use case is present, and each use case contains a main flow and an alternative flows section.
    The alternative flows section can contain zero or more alternative flows. If no alternative flow is specified, it is set to \texttt{None}.

    \item \textbf{Step numbering and format:}
    Main Flow steps are numbered consecutively from one, and each step contains the required \textit{Action $\rightarrow$ Response} separator.

    \item \textbf{Alternative-flow consistency:}
	Each alternative flow has a \texttt{[Step X]} anchor that refers to an existing step in the corresponding main flow.

	\item \textbf{Traceability annotations:}
	Main-flow steps without a \texttt{[Ref: AC\_i]} annotation produce warnings rather than validation failures, as some steps may be added by the LLM to complete the main flow or connect requirement-supported operations.
\end{itemize}

Each use case is validated independently.
If any mandatory check fails, the LLM regenerates the complete set of use cases from the original user story and ACs.
This process allows up to five generation attempts, including the initial attempt.
The overall result is marked \textsc{PASS} when no mandatory check fails, whereas warnings alone do not affect the result.
If validation still fails after the fifth attempt, the process stops, and manual inspection of the user story is required to identify and resolve potential requirement issues.
The validated use cases provide the information required for deterministic CFG construction in Stage~2.

\subsection{Stage 2: CFG Construction and Path Derivation}
\label{sec:stage2}

In Stage~2, a deterministic program constructs CFGs from the structured use cases produced in Stage~1. 
It then derives execution paths through these CFGs. 
The predefined use case schema allows both operations to be performed programmatically without further LLM involvement.

\subsubsection{CFG Construction}
\label{sec:cfg_construction}

Algorithm~\ref{alg:cfg-paths} describes how a CFG is constructed from a structurally valid use case. 
Given a main flow $MF = \langle m_1, \ldots, m_k \rangle$ and a set of alternative flows $AF = \{a_1, \ldots, a_n\}$, the algorithm represents each main-flow step as a node and connects consecutive steps with sequential edges. 
Each alternative flow $a_j$ is represented by a distinct terminal node and connected to its anchored main-flow step $m_{\rho_j}$ through a branch edge specified by the \texttt{[Step X]} anchor.

A main-flow node $m_i$ with one or more anchored alternative flows has the corresponding branch successors and, if $i<k$, a sequential successor. 
When an alternative flow is anchored to the final step $m_k$, that node remains the terminal node of the \emph{Happy Path} while also having alternative branch successors. 
Alternative-flow nodes have no outgoing edges, as alternative outcomes do not rejoin the main flow. 
The resulting CFG is acyclic, with $m_1$ as its single entry node and terminal nodes representing main-flow completion or alternative outcomes.

\begin{algorithm}[t]
\footnotesize
\caption{Use-Case-Level CFG Construction and Path Enumeration}
\label{alg:cfg-paths}
\begin{algorithmic}[1]
\renewcommand{\algorithmicrequire}{\textbf{Input:}}
\renewcommand{\algorithmicensure}{\textbf{Output:}}
\renewcommand{\algorithmiccomment}[1]{\hfill $\triangleright$ #1}

\REQUIRE Main flow $MF = (m_1, \ldots, m_k)$, $k \ge 1$;
         alternative flows modeled as terminal branch nodes $AF = (a_1, \ldots, a_n)$, $n \ge 0$;
         anchor index $\rho_j \in \{1, \ldots, k\}$ for each $a_j$;
         $\{m_1, \ldots, m_k\} \cap \{a_1, \ldots, a_n\} = \emptyset$
\ENSURE Use-case-level CFG $G = (V, E)$ and labeled set of paths $P$

\STATE $V \gets \{m_1, \ldots, m_k\} \cup \{a_1, \ldots, a_n\}$
\STATE $E \gets \{(m_i, m_{i+1}) \mid 1 \le i < k\}$
       \COMMENT{sequential main-flow edges}

\FOR{$j = 1$ to $n$}
    \STATE $E \gets E \cup \{(m_{\rho_j}, a_j)\}$
           \COMMENT{branch edge to terminal alternative node}
\ENDFOR

\STATE $G \gets (V, E)$
\STATE $P \gets \{((m_1, \ldots, m_k), \emph{Happy Path})\}$

\FOR{$j = 1$ to $n$}
    \STATE $P \gets P \cup
           \{((m_1, \ldots, m_{\rho_j}, a_j),
             \emph{Alternative Path})\}$
\ENDFOR

\RETURN $(G, P)$
\end{algorithmic}
\end{algorithm}

\subsubsection{Execution-Path Derivation}
\label{sec:path_derivation}

We adopt the simple-path definition from our previous study~\cite{yang2025llmcfg}, but exploit the specific CFG structure described above to derive paths directly.
Given the constructed CFG, Algorithm~\ref{alg:cfg-paths} derives all entry-to-terminal paths.
The path set contains one \emph{Happy Path}, which follows the complete main flow, and one \emph{Alternative Path} for each alternative flow.
Specifically, an alternative path follows the main-flow prefix from $m_1$ to the corresponding anchor $m_{\rho_j}$ and then traverses the branch edge $(m_{\rho_j},a_j)$.
Thus, a use case with $n$ alternative flows yields exactly $n+1$ paths.

Each path is an ordered sequence of CFG nodes and is labeled as a \emph{Happy Path} or an \emph{Alternative Path} according to its terminal node.
Each node retains the behavioral content of its corresponding main-flow step or alternative flow, while its identifier preserves the correspondence to the originating use-case element.
Since each use case has an independent CFG, every derived path is confined to a single use case.
The resulting labeled paths are passed to Stage~3 for path-conditioned test case generation.

\subsection{Stage 3: Path-Conditioned Test Case Generation}

Stage~3 uses an LLM to generate one or more structured test cases from each path derived in Stage~2.
Each path is processed independently along with its source user story and ACs, allowing test cases for different paths to be generated in parallel.

For each path, the LLM first identifies the testing objective, relevant conditions, preconditions, and expected outcome.
For a path that follows an alternative-flow branch, the LLM uses the branch condition to determine the input required at the corresponding anchor step to take that branch. The alternative flow then provides the subsequent behavior and expected response along that path. Based on this information, the LLM constructs a test case that exercises the specified alternative flow.
A path with a single coherent testing objective produces one test case.
If a path contains multiple independently testable objectives, the LLM decomposes it into multiple self-contained test cases while preserving the relevant path segments and their execution order.
For example, when a path includes the requirement ``verify the phone number via a text message or phone call,'' the LLM treats the two verification methods as separate testing objectives and generates a test case for each.
The decomposition must not introduce steps, inputs, conditions, or expected results unsupported by the path or its source requirements.

For each testing objective, the LLM constructs a test case containing a description, actor, precondition, and an ordered sequence of steps.
Each step specifies an input and its expected system response, and the steps are numbered consecutively.
The generated test cases are returned as a JSON array conforming to a predefined schema.
The outputs from all path-level invocations are then merged into a single test suite.

To support reproducibility, the prompts used in Stages~1 and~3 and the source code implementing all three stages of \TGen\/ are publicly available in our GitHub repository~\cite{llmus_tgen}.

\section{Experimental Setup
\label{sec:experimentalsetup}}
To evaluate the effectiveness of \TGen{}, we formulate three research questions (RQs) and conduct experiments across multiple models and baselines.
This section presents the RQs and describes the experimental design, including the datasets, baseline methods,  evaluation procedure, evaluation metrics, and experimental settings. 
The experimental results are reported and analyzed in Section~\ref{sec:experimentalresults}.

\subsection{Research Questions
\label{section:RQs}}
We address the following three RQs to evaluate \TGen{} in terms of test-suite quality, output stability across repeated runs, and generation cost and time. 
\begin{itemize}
    \item 
    \textbf{RQ1: How does \TGen\/ compare with the baseline methods in terms of test-suite quality?}  
    We assess test-case quality along three dimensions: reference-test coverage, test-case fragmentation, and requirement-unsupported behavior. 
    Reference-test coverage and fragmentation are measured against human-written reference test cases, while requirement-unsupported behavior captures behaviors in generated test cases that are not supported by the user story and its associated ACs. 
    The evaluation covers all 60 user stories.
    
    \item 
    \textbf{RQ2: How does \TGen\/ compare with the baseline methods in terms of output stability across repeated runs?}  
    Because LLM-based generation is stochastic, repeated runs on the same input can yield different test suites. 
    Using a subset of 30 user stories, we execute each method ten times per user story under each generation model and evaluate both test-case count stability and semantic consistency across runs.

    \item 
    \textbf{RQ3: How does \TGen\/ compare with the baseline methods in terms of generation cost and time?}
    We measure the number of LLM calls, total token consumption, and generation time per user story.
    
\end{itemize} 

\subsection{Dataset}

We evaluate \TGen\/ using the dataset introduced by \citet{chinnaswamy2024user}. 
The dataset comprises 60 user stories and 210 associated ACs from six software projects.
Table~\ref{tab:dataset} summarizes these projects, which cover six application domains: weather services, smart parking, social networking, event planning, online trading, and healthcare and wellness.

\begin{table}[t]
\centering
\footnotesize
\caption{Characteristics of the user story dataset.}
\label{tab:dataset}
\renewcommand{\arraystretch}{1.15}
\begin{tabular}{p{3cm} p{4cm} c c c c}
\toprule
\textbf{Project} &
\textbf{Description} &
\textbf{\#US} &
\textbf{\#AC} &
\textbf{Avg. AC/US} &
\textbf{Avg. Words/US} \\
\midrule

Weather Alert &
Weather information and alert services &
10 & 10 & 1.0 & 42 \\

Parking Finder &
Parking search and reservation management &
10 & 24 & 2.4 & 62 \\

Social Media Account &
Account creation and social interaction management &
10 & 27 & 2.7 & 56 \\

Event Planning &
Event organization and budget management &
10 & 49 & 4.9 & 119 \\

Online Trading &
Stock analysis and trading management &
10 & 50 & 5.0 & 99 \\

Healthcare and Wellness &
Personal health monitoring and consultation services &
10 & 50 & 5.0 & 110 \\

\midrule
\textbf{Total/Average} &
-- &
\textbf{60} &
\textbf{210} &
\textbf{3.5} &
\textbf{81} \\

\bottomrule
\end{tabular}
\end{table}

Across the six projects, the average user story length ranges from 42 to 119 words, and the average number of ACs per user story ranges from 1.0 to 5.0.
This diversity provides a basis for evaluating \TGen\/ on user stories from different application domains, with varying lengths and numbers of associated ACs.

\subsection{Baseline Approaches}
\label{sec:baseline}

To evaluate \TGen\/, we compare it with two LLM-based baselines representing different generation paradigms: \textit{direct test case generation} and \textit{scenario-based acceptance-test generation}. 
Both baselines receive the same user stories and associated ACs and use the same generation models as \TGen\/.

\textbf{LLM-Direct.}
We implement LLM-Direct as a representative direct-generation baseline.
Given a user story and its associated ACs, the LLM is prompted to act as a software testing expert and generate abstract test cases in a single LLM call.
To enable consistent evaluation, we align its output with the JSON schema used by \TGen\/. 
Unlike \TGen\/, LLM-Direct does not construct intermediate use cases or control flow graphs before generating test cases.

\textbf{AutoUAT.}
AutoUAT \cite{ferreira2025acceptance} is an LLM-based approach that generates Gherkin acceptance test scenarios from user stories and their associated ACs. 
It provides a relevant baseline for evaluating scenario-based test generation from requirements. 
Unlike \TGen\/, which constructs use cases and control flow graphs, derives execution paths, and generates abstract test cases from these paths, AutoUAT generates Gherkin scenarios directly from the input requirements. 
In its original pipeline, TestFlow further uses these Gherkin scenarios, together with the HTML source code of the web pages under test, to generate executable Cypress test scripts. 
In this study, we evaluate the generated Gherkin scenarios directly without generating the downstream Cypress scripts, as our comparison focuses on abstract test cases rather than implementation-specific executable tests.

These baselines provide complementary points of comparison. 
LLM-Direct represents direct test case generation from requirements without intermediate behavioral representations, whereas AutoUAT represents scenario-based acceptance-test generation using Gherkin specifications. 
Together, they allow us to examine the contributions of explicit behavioral modeling and CFG-based path generation in \TGen\/.

\subsection{Evaluation Procedures and Metrics}

\subsubsection{Overview of the Evaluation Design}
Evaluating LLM-generated test cases involves challenges beyond those encountered in conventional test generation, particularly generation non-determinism and the risk of producing behaviors unsupported by the input requirements~\cite{setiani2025quality}. 
An effective evaluation should therefore assess whether generated test suites cover the behaviors specified in the requirements and whether generated test cases introduce plausible but requirement-unsupported behaviors~\cite{setiani2025quality}. 
It should also account for differences in test-case granularity, as a single complete scenario may be fragmented into multiple generated test cases~\cite{merz2015bridging}. 
Despite these challenges, systematic evaluation of LLM-generated test cases remains limited~\cite{yin2024leveraging}. 
We therefore evaluate \TGen\/ along three dimensions: \textit{test-suite quality}, \textit{output stability}, and \textit{generation cost and time}.

\begin{figure}
    \centering
    \includegraphics[width=\linewidth]{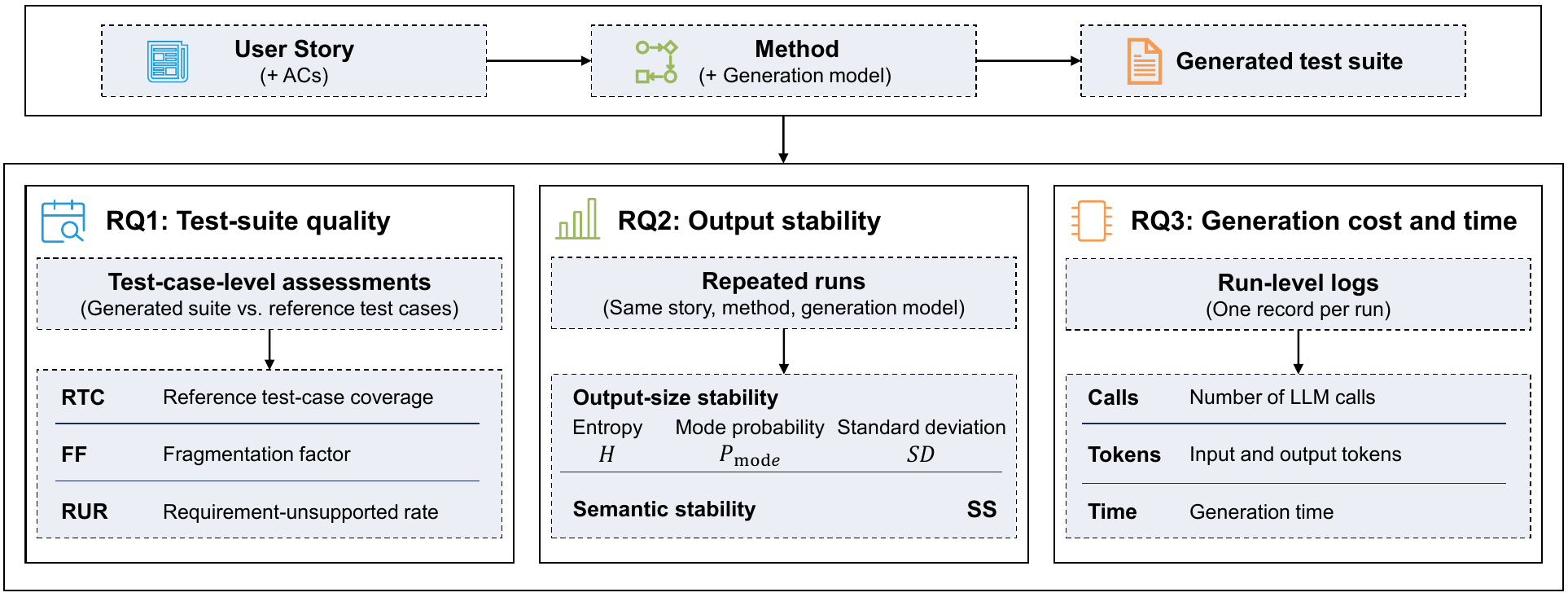}
    \caption{Overview of the evaluation framework.}
    \Description{The evaluation framework covers test-suite quality, output stability across repeated runs, and generation cost and time.}
    \label{fig:eval_framework}
\end{figure}

Figure~\ref{fig:eval_framework} summarizes the evaluation design. 
Test-suite quality is assessed in terms of reference-test coverage, test-case fragmentation, and requirement-unsupported behavior. 
Output stability is evaluated across repeated runs, while generation cost and time are measured in terms of LLM calls, token consumption, and generation time.

\begin{itemize}
    \item  \textbf{Test-Suite Quality (RQ1).}
    We assess generated test suites using three metrics: \textit{Reference Test-case Coverage} (RTC), \textit{Fragmentation Factor} (FF), and \textit{Requirement-Unsupported Rate} (RUR). 
	RTC measures how well generated test cases cover human-written reference test cases. 
	All three metrics are derived from test-case-level assessments of reference test-case mapping, requirement support, and acceptability. 
	We define these metrics in Section~\ref{sec:quality-metrics}.

    \item  \textbf{Output Stability (RQ2).}
    We compare test suites generated across repeated runs for the same user story, method, and generation model. 
	We measure output-size stability and semantic stability, as defined in Section~\ref{sec:stability-metrics}.

    \item  \textbf{Generation Cost and Time (RQ3).}
    For each run, we record the number of LLM calls, total input and output tokens, and generation time.
\end{itemize}

\subsubsection{Test-Suite Quality (RQ1)}
\label{sec:quality-metrics}
\begin{figure}[!t]
    \centering
    \includegraphics[width=\linewidth]{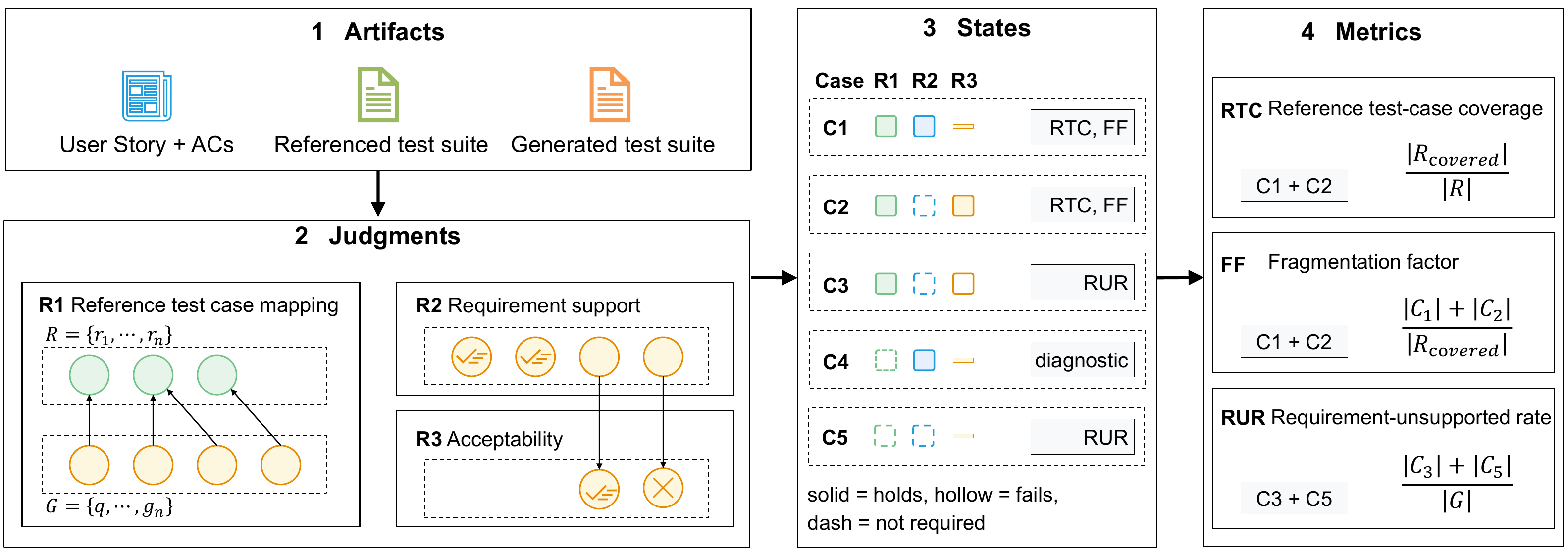}
    \caption{Overview of the rubric-based LLM judge.}
    \Description{Overview of the LLM assessment framework.}
    \label{fig:llm_eval_framework}
\end{figure}

RQ1 compares the quality of test suites generated by \TGen\/ and existing methods. 
We evaluate each generated test suite against the human-written reference test suite for the same user story.
Figure~\ref{fig:llm_eval_framework} illustrates the rubric-based LLM evaluation process, showing how generated test cases are judged and classified against the reference suite and how the resulting judgments are used to compute the quality metrics.

\textit{(1) Human-written reference suite.}
Three senior test engineers from our industrial partner constructed the reference test cases. 
Each engineer was assigned to four of the six project datasets, so each dataset was covered by two engineers. 
For each user story, the two assigned engineers independently prepared test cases. 
In practice, test engineers do not treat behaviors requiring clarification as expected system behaviors. 
Instead, they first confirm such behaviors with the relevant stakeholders. 
Accordingly, a reference test case was included only when its main behavioral scenario and expected result were specified or directly implied by the user story and ACs.
The two engineers then held a consensus meeting to reconcile differences and establish a final set of test cases. 
For each user story, the resulting collection forms its human-written reference test suite. 

We use the resulting reference suites as comparison baselines and distinguish reference mapping from requirement support.
At the test-case level, each generated test case is mapped to at most one reference test case based on the correspondence between their main behavioral scenarios.
At the suite level, we use these mappings to determine how many reference test cases are covered by the generated test suite.

\textit{(2) Rubric-based LLM evaluation.}
Assessing generated test suites against human-written reference suites requires repeated test-case-level semantic comparisons. 
Manual assessment remains a common approach~\cite{ferreira2025acceptance, trong2026business}, but it is labor-intensive and can vary with reviewers' experience and interpretation. 
An LLM-as-a-Judge protocol offers an alternative for automating such assessments, although LLM judgments can be affected by various biases~\cite{zheng2023judging}. 
Rubric-based evaluation uses explicit criteria to guide LLM judgments and has been explored in multidimensional text evaluation~\cite{hashemi2024llm}. 
However, recent work highlights the importance of rubric quality for reliable evaluation and reports a substantial gap between human-written and model-generated rubrics~\cite{zhang2026rubricbench}. 
We therefore developed a task-specific rubric through domain-expert review and iterative calibration, and froze the rubric and its corresponding prompt before the RQ1 evaluation.

The first author, who has over ten years of software testing experience, initially drafted the rubric.
Two senior test engineers then reviewed the draft for clarity, completeness, and applicability. 
We operationalised the rubric as a fixed evaluation prompt and used \textit{Gemini~3.8 Flash} as the judge throughout the RQ1 evaluation. 
\textit{Gemini~3.8 Flash} was not among the three models used to generate test suites.  
The judge receives the user story, ACs, reference test cases, and generated test suite, but not the generation method or model identity.
For each generated test case, it produced structured judgments on reference mapping, requirement support, and the acceptability of unsupported elaborations, together with supporting evidence.
The temperature was set to zero for all judgments.

For calibration, we selected the first user story from each of the six datasets and used the suites generated by Claude Opus 4.6 for all three methods, yielding 18 calibration suites. 
The same judge assessed these suites, and the two test engineers reviewed its judgments against the corresponding user stories, ACs, and reference test cases.
We used their feedback to refine the rubric and prompt in two rounds, after which both were frozen for the RQ1 evaluation.
The review revealed ambiguities in three aspects: distinguishing scenario-level correspondence from superficial overlap in reference mapping, separating requirement-supported behavior from additional, unsupported mechanisms or constraints in requirement support, and determining whether differences from mapped reference test cases constitute material extensions. 
We refined the rubric and prompt accordingly, clarifying the judgment criteria and their order, as well as the distinction between necessary operational details and unsupported behavioral extensions.
The calibration suites were used only for rubric and prompt development and were not treated as an independent validation sample for assessing post-calibration judge reliability.

\textit{(3) Test-case judgments and classification.}
As shown in Figure~\ref{fig:llm_eval_framework}, the rubric defines three types of judgments: reference test case mapping, requirement support, and conditional acceptability.
Reference mapping determines whether a generated test case corresponds to a human-written reference test case. 
The judge assesses this correspondence based on test intent, triggering conditions, key behavioral steps, and expected responses. 
Two test cases need not use identical wording, but their main behavioral scenarios must correspond.
Unlike lexical similarity metrics such as BLEU and ROUGE~\cite{arora2024generating}, which capture surface-level text overlap and may not reflect behavioral equivalence~\cite{sulem2018bleu,li2024llms}, this assessment focuses on behavioral correspondence.

Requirement support determines whether the core behaviors of a generated test case are supported by the user story and ACs, or by directly supporting evidence in its mapped reference test case.
Reference mapping and requirement support are assessed independently. 
Thus, a generated test case may map to a reference test case but still be classified as unsupported if it introduces core behaviors that lack sufficient supporting evidence.

For a generated test case that is mapped to a reference test case but contains unsupported content, the judge performs an additional acceptability assessment. 
This assessment determines whether the unsupported content is a reasonable elaboration of the mapped scenario or introduces behavior beyond that scenario. 
The content is considered acceptable if it elaborates on the mapped scenario without changing the meaning or scope of the specified behavior;
otherwise, it is considered unacceptable. 
Unmapped test cases do not undergo this assessment because no corresponding reference scenario is available for comparison.
We use fixed decision rules to assign each generated test case to one of five mutually exclusive categories:
\begin{align}
    C_1 &= \text{Mapped + Supported}, \\
    C_2 &= \text{Mapped + Unsupported + Acceptable}, \\
    C_3 &= \text{Mapped + Unsupported + Unacceptable}, \\
    C_4 &= \text{Unmapped + Supported}, \\
    C_5 &= \text{Unmapped + Unsupported}.
\end{align}
The acceptability assessment applies only to mapped test cases containing unsupported content, distinguishing \(C_1\) from \(C_3\). 
No additional assessment is needed for \(C_1\) or \(C_4\), as their content is supported by the requirements. 
Although \(C_5\) also contains unsupported content, it cannot undergo this assessment because no corresponding reference scenario is available. 
Thus, the absence of an acceptability label for \(C_5\) does not imply that its content is acceptable.

\begin{table*}[t]
\centering
\caption{An illustrative example of the five test-case categories
for online book renewal.}
\label{tab:classification_example}
\small
\renewcommand{\arraystretch}{1.2}

\noindent
\textbf{(a) User story, ACs, and reference test suite}

\vspace{3pt}
\begin{tabularx}{\textwidth}{
    @{}
    >{\raggedright\arraybackslash}p{0.10\textwidth}
    >{\raggedright\arraybackslash}X
    @{}
}
\toprule
\textbf{Item} & \textbf{Description} \\
\midrule

User Story &
As a library member, I want to renew books online,
so I can keep them longer without visiting the library. \\

AC1 &
The system should provide the option to renew a book
that is not overdue and not reserved by another member. \\

AC2 &
After renewal, the due date should be extended. \\

\midrule
$r_1$ &
Successfully renew a book that is not overdue and not
reserved by another member. \\

$r_2$ &
Reject renewal for overdue books. \\

$r_3$ &
Reject renewal for books reserved by another member. \\

\bottomrule
\end{tabularx}

\vspace{10pt}

\noindent
\textbf{(b) Generated test cases and their classifications}

\vspace{3pt}
\begin{tabularx}{\textwidth}{
    @{}
    >{\raggedright\arraybackslash}X
    >{\centering\arraybackslash}p{0.10\textwidth}
    >{\centering\arraybackslash}p{0.14\textwidth}
    >{\centering\arraybackslash}p{0.17\textwidth}
    >{\centering\arraybackslash}p{0.09\textwidth}
    @{}
}
\toprule
\textbf{Generated test case}
& \textbf{Mapping}
& \textbf{Support}
& \textbf{Acceptability}
& \textbf{Category} \\
\midrule

$g_1$: Successfully renew an eligible borrowed book online
& $r_1$ & Supported & N/A & $C_1$ \\

$g_2$: Successfully renew a book due tomorrow that is not reserved
by another member
& $r_1$ & Unsupported & Acceptable & $C_2$ \\

$g_3$: Verify renewal option is not available for an overdue book
& $r_2$ & Unsupported & Unacceptable & $C_3$ \\

$g_4$: Verify renewal option is not available for a book reserved
by another member
& $r_3$ & Unsupported & Unacceptable & $C_3$ \\

$g_5$: Verify that the due date is extended after successful renewal
& $r_1$ & Supported & N/A & $C_1$ \\

$g_6$: Verify renewal is not allowed for a book that is both overdue
and reserved by another member
& -- & Supported & N/A & $C_4$ \\

$g_7$: Verify renewed due date remains visible after leaving and
returning to the borrowed books page
& -- & Unsupported & N/A & $C_5$ \\

\bottomrule
\end{tabularx}

\vspace{3pt}
\begin{minipage}{\textwidth}
\footnotesize
\end{minipage}

\end{table*}

To illustrate the application of the classification rules, 
Table~\ref{tab:classification_example} presents an example of online book renewal. 
Table~\ref{tab:classification_example}(a) shows the user story, its ACs, and the corresponding reference test suite. 
Table~\ref{tab:classification_example}(b) presents example generated test cases and their classifications, including their reference mappings, requirement support, and acceptability judgments. 
For brevity, only the descriptions of the generated test cases are included, rather than their complete specifications. 
Together, these examples illustrate how the three judgments determine the final classification of each generated test case.

\textit{(4) Quality metrics.}
Based on the above classification, we use three complementary metrics to evaluate generated test-suite quality: RTC, FF, and RUR. 
As shown in Figure~\ref{fig:llm_eval_framework}, the five categories determine how generated test cases are accounted for in each metric. 
Only \(C_1\) and \(C_2\) are treated as acceptable matches in the reference-based evaluation of RTC and FF. 
For RUR, \(C_3\) and \(C_5\) contribute to the numerator, while all generated test cases are included in the denominator. 
We exclude \(C_2\) from the RUR numerator so that reasonable elaborations of existing scenarios are not penalized as unsupported behavior. 
\(C_4\) is not credited in RTC or FF and does not contribute to the RUR numerator; however, it remains in the RUR denominator and serves as a diagnostic for requirement-supported behavior absent from the reference suite.

Specifically, RTC measures the proportion of reference test cases covered, FF measures the average number of acceptable generated test cases per covered reference test case, and RUR measures the proportion of generated test cases in categories \(C_3\) or \(C_5\). 
These metrics are defined as follows:
\begin{itemize}
    \item \textit{Reference Test-case Coverage} (RTC).
RTC measures the proportion of human-written reference test cases to which at least one coverage-eligible generated test case is mapped.
It provides an indication of how well the generated test suite covers the behaviors represented by the reference test suite.
Let \(R\) denote the set of reference test cases, and let \(\mathcal{C}_i\) denote the set of generated test cases assigned to category \(C_i\). 
Let \(m\) denote the mapping function that maps each coverage-eligible generated test case \(g\) to its corresponding reference test case. 
The set of covered reference test cases is defined as:
\begin{equation}
    R_{\mathrm{covered}}
    =
    \left\{
        r \in R
        \mid
        \exists g \in \mathcal{C}_1 \cup \mathcal{C}_2 :
        m(g)=r
    \right\}.
\end{equation}
RTC is defined as:
\begin{equation}
    \operatorname{RTC}
    =
    \frac{|R_{\mathrm{covered}}|}{|R|}.
\end{equation}
A higher RTC indicates that a larger proportion of reference test cases have at least one coverage-eligible generated test case mapped to it.

\item \textit{Fragmentation Factor} (FF).
FF measures the average number of coverage-eligible generated test cases mapped to each covered reference test case.
Such fragmentation may cause generated test cases to repeat some test steps and exercise the same behaviors, resulting in redundant test execution and additional testing time and resource consumption~\cite{pan2026requirements}.
It is defined as:
\begin{equation}
    \operatorname{FF}
    =
    \frac{
        |\mathcal{C}_1|+|\mathcal{C}_2|
    }{
        |R_{\mathrm{covered}}|
    }.
\end{equation}
An FF value of 1 means that each covered reference test case has exactly one coverage-eligible generated test case mapped to it, representing the lowest possible fragmentation.
Values greater than 1 indicate that some reference test cases have multiple mapped generated test cases, with larger values indicating greater fragmentation.

\item \textit{Requirement-Unsupported Rate} (RUR).
RUR measures the proportion of generated test cases that contain core behaviors unsupported by the requirements, even if these behaviors appear plausible.
It covers test cases in \(C_3\) and \(C_5\).
The distinction between the two categories lies in reference mapping. 
Test cases in \(C_3\) have a reference mapping but contain at least one core behavior unsupported by both the user story and its ACs and not directly supported by the mapped reference test case. 
In contrast, test cases in \(C_5\) have no reference mapping and contain at least one core behavior unsupported by the user story or its ACs.

Let \(G\) denote the complete set of generated test cases.
RUR is defined as:
\begin{equation}
    \operatorname{RUR}
    =
    \frac{
        |\mathcal{C}_3|+|\mathcal{C}_5|
    }{
        |G|
    }.
\end{equation}
All generated test cases are included in the denominator, including those in \(C_4\), which are supported by the requirements but have no reference mapping.
A lower RUR indicates a smaller proportion of generated test cases containing unacceptable unsupported behavior.
\end{itemize}

\subsubsection{Output Stability (RQ2)}
\label{sec:stability-metrics}
LLM-based test generation methods can produce different test suites across repeated runs, even when the input and generation settings are held fixed, due to the non-deterministic nature of LLMs \cite{ouyang2025empirical, setiani2025quality}. 
This variability can compromise the reproducibility of LLM-based software engineering workflows \cite{ouyang2025empirical}. 
In practical software testing, however, consistent outputs are desirable when the same requirements are processed using the same method. 
We therefore evaluate output stability by repeatedly applying each method to the same input user story and examining the consistency of the resulting test suites. 
Specifically, we consider two dimensions: \textit{output-size stability}, which concerns the reproducibility of the number of generated test cases, and \textit{semantic stability}, which concerns the consistency of test-case content.

\textit{(1) Output-Size stability}.
We measure output-size stability by examining the distribution of test-case counts across $N$ executions for each user story, method, and generation model. 
Let \(n_i\) denote the number of test cases generated in the \(i\)-th execution, where \(i \in \{1,\ldots,N\}\), and let \(p_k\) denote the proportion of executions that generate exactly \(k\) test cases. 
We characterize this distribution using three statistics: \textit{entropy} (\(H\)), \textit{mode probability} (\(P_{\mathrm{mode}}\)), and \textit{population standard deviation} (\(SD\)), as follows:
\begin{itemize}
    \item \textit{Entropy} (\(H\)). Following Shannon~\cite{shannon1948mathematical}, we measure the entropy of the empirical test-case count distribution as:
    \begin{equation}
    H = -\sum_{k:p_k>0} p_k \log_2 p_k.
    \end{equation} 
    It quantifies the uncertainty in the test-case count distribution. 
    Lower values indicate a more concentrated distribution and therefore greater output-size stability.
    In general, \(H\) is bounded by \(0 \leq H \leq \log_2 N\) bits.  
    Specifically, \(H=0\) if and only if all \(N\) executions generate the same number of test cases. 
    This indicates perfect output-size stability but does not imply identical test-case content across executions.

    \item \textit{Mode probability} (\(P_{\mathrm{mode}}\)). The mode probability is defined as:
    \begin{equation}
    P_{\mathrm{mode}} = \max_k p_k.
    \end{equation}
    It represents the proportion of executions that produce the most frequently occurring number of test cases. 
	Its theoretical range is \([1/N,1]\).
	Higher values indicate greater output-size stability, with \(P_{\mathrm{mode}}=1\) indicating that all executions produce the same number of test cases.

    \item \textit{Population standard deviation} (\(SD\)). The population standard deviation is defined as:
    \begin{equation}
    SD = \sqrt{\frac{1}{N}\sum_{i=1}^{N}(n_i-\bar{n})^2},
    \qquad
    \bar{n}=\frac{1}{N}\sum_{i=1}^{N}n_i.
    \end{equation}
    It measures the dispersion of test-case counts around their mean, with lower values indicating smaller fluctuations across executions. 
    Because \(SD\) is scale-dependent and the methods differ in their average output sizes, we interpret it alongside \(H\) and \(P_{\mathrm{mode}}\) rather than using it alone to compare output-size stability across methods.
\end{itemize}

\textit{(2) Semantic stability}.
Semantic stability measures the consistency of test-case content across repeated executions of the same user story under a fixed method and generation model. 
For each user story, we compare the test suites from all pairs of the $N$ executions, resulting in $C_N^2=\binom{N}{2}$ pairwise comparisons.

To compare test cases produced in different output formats, we derive a textual representation of each test case. 
For \TGen\/ and LLM-Direct, we use the \texttt{DESCRIPTION} field to represent each test case. 
AutoUAT test cases are represented by their scenario titles and steps, as the titles alone are often too brief to capture the full scenario details.
Gherkin keywords (e.g., \texttt{Given}, \texttt{When}, and \texttt{Then}) and formatting markers are removed from the step text. 
The cleaned steps are combined with the title, and the resulting text is normalized by collapsing whitespace and converting it to lowercase. 
We encode these representations using \texttt{all-MiniLM-L6-v2} and compute cosine similarities between test cases across each suite pair.

For each suite pair, the Hungarian algorithm~\cite{kuhn1955hungarian} finds a one-to-one assignment that maximizes the total cosine similarity across candidate test-case pairs. 
Following the threshold setting adopted in prior work~\cite{masuda2026generating, yang2025llmcfg}, we retain only assigned pairs with a cosine similarity of at least \(\tau=0.70\).
The same threshold is applied to all three methods.

We adapt the Jaccard index~\cite{jaccard1912distribution} to measure the similarity between two test suites based on their semantically matched test cases.
Let \(M_{ij}(\tau)\) denote the number of assigned test-case pairs between suites \(S_i\) and \(S_j\) whose cosine similarities are at least \(\tau\).
We use \(M_{ij}(\tau)\) as the effective intersection size between the two suites.
The semantic stability score (\(SS\)) is defined as the mean of the Jaccard-style similarities across all pairwise suite comparisons:
\begin{equation}
    SS =
    \frac{1}{C_N^2}
    \sum_{1\leq i<j\leq N}
    \frac{M_{ij}(\tau)}
    {|S_i|+|S_j|-M_{ij}(\tau)}.
\end{equation}
\(SS\) ranges from 0.0 to 1.0.
A value of 0.0 indicates that no test-case pairs meet the similarity threshold, whereas a value of 1.0 indicates that every pair of test suites has the same number of test cases and that all test cases are matched one-to-one with cosine similarities of at least \(\tau\).
Higher values indicate greater semantic stability.
Unlike RTC in RQ1, which evaluates test-suite coverage against the reference test suite, \(SS\) measures the consistency among test suites generated across repeated executions of the same user story.

For RQ2, we select the first five user stories from each of the six datasets in their original order, yielding a fixed subset of 30 user stories.
For each user story, generation method, and generation model, we perform 10 independent executions, resulting in a total of 
\(2{,}700\)
runs. 
We analyze each generation model separately and do not pool results across models.
The unit of analysis is the user story. 
For each user story, method, and model, these 10 executions are used to derive one observation for each stability metric. 
Thus, each combination of a generation method and a generation model yields 30 story-level observations.
Comparisons between methods use paired story-level observations, with each pair corresponding to the same user story.  
When counting generated test cases, each Gherkin scenario produced by AutoUAT is counted as one test case.

\subsubsection{Generation Cost and Time (RQ3)}
\label{sec:cost-time}
LLM-based test case generation incurs additional operational cost, particularly when multiple LLM interactions are required. 
For example, agentic workflows can involve many sequential LLM interactions, leading to substantial token consumption and inference costs \cite{bouzenia2025repairagent}. 
Similar costs may arise in \TGen\/, which introduces an intermediate use-case modeling stage and a validity-checking mechanism that may trigger additional LLM calls. 
We therefore evaluate generation cost and time using three metrics: \textit{the number of LLM calls}, \textit{token consumption}, and \textit{generation time}, listed as follows:
\begin{itemize}
    \item \textit{Number of LLM calls}.
We record the total number of LLM calls required to generate the final test cases. This count includes calls made during intermediate modeling, path-specific test case generation, and validation-triggered regeneration.

\item \textit{Token consumption}.
We measure token consumption as the sum of input and output tokens across all LLM calls involved in generating the final test cases. If a generated use case fails validation and must be regenerated, the tokens consumed by both the initial generation and all subsequent regeneration attempts are included.

\item \textit{Generation time}.
We measure generation time as the time elapsed from the submission of a user story and its ACs to the production of the final test cases. All approaches are evaluated in the same execution environment; within each model condition, they use the same model version and inference settings. The measured time includes all intermediate steps, LLM interactions, validity checks, and validation-triggered regeneration.
\end{itemize}

\subsection{Implementation Details
\label{sec:implementation}}

The experiments were conducted on a Windows~10 workstation using Python~3.12.4 \cite{python3124}. 
Conda~24.5.0 \cite{anaconda2450} was used to maintain a consistent runtime environment across all experiments.

We evaluated three generation models through a common chat-completion interface: \textit{GPT-5.5}, \textit{Claude Opus~4.6}, and \textit{Kimi~K3}. 
All three models were used in RQ1--RQ3. 
All LLM requests used a temperature of $0.0$ and a maximum output length of 6,000 tokens. 
For each model, all compared methods used the same configuration.

RQ1 was evaluated using \textit{Gemini~3.8 Flash} as the sole LLM judge.
This model is distinct from all three generation models, reducing concerns about self-evaluation. 
The judge assessed the semantic properties of the generated test cases, and a Python script computed the RQ1 metrics based on its assessments.

To support reproducibility, all datasets, prompts, configuration files, implementation code, and evaluation scripts are publicly available in our GitHub repository~\cite{llmus_tgen}.

\section{Results}
\label{sec:experimentalresults}

This section presents the experimental findings and provides detailed answers to the three RQs defined in Section~\ref{section:RQs}. 

\subsection{Answer to RQ1: Test-Suite Quality}
\label{sec:rq1}

We assess test-suite quality along the three dimensions defined in Section~\ref{sec:quality-metrics}: RTC, FF, and RUR.  
All metric values reported in this section were derived from the LLM evaluator's assessments (Figure~\ref{fig:llm_eval_framework}).
The results reveal different performance patterns across the three dimensions.  
The proposed approach produces less fragmented test suites and fewer requirement-unsupported behaviors than both baselines, but achieves lower reference-test coverage. 
The remainder of this subsection examines these differences in greater detail.

\begin{table}[t]
    \centering
    \setlength{\tabcolsep}{3.5pt}
    \caption{Average Evaluation Metrics for Test Cases Generated by the Three Generation Models.}
    \label{tab:rq1_results}
    \footnotesize
    \begin{tabular}{l|l|
        >{\centering\arraybackslash}p{13mm}|
        >{\centering\arraybackslash}p{13mm}|
        >{\centering\arraybackslash}p{13mm}|
        >{\centering\arraybackslash}p{13mm}}
        \hline
        \textbf{Generation Model} & \textbf{Method} & \textbf{\#TC}$\,\downarrow$
& \textbf{RTC}$\,\uparrow$ & \textbf{FF}$\,\downarrow$ & \textbf{RUR}$\,\downarrow$ \\
        \hline

        \multirow{3}{*}{GPT-5.5}
        & LLM-Direct & 10.38 & 96.73\% & 3.49 & 17.12\% \\
        & AutoUAT & 21.58 & \textbf{99.43\%} & 5.72 & 26.22\% \\
        & \textbf{Proposed} & \textbf{5.45} & 90.41\% & \textbf{1.74} & \textbf{2.18\%} \\
        \cline{1-6}

        \multirow{3}{*}{Kimi~K3}
        & LLM-Direct & 11.75 & \textbf{96.86\%} & 2.93 & 35.24\% \\
        & AutoUAT & 24.12 & 96.06\% & 5.74 & 34.48\% \\
        & \textbf{Proposed} & \textbf{3.92} & 88.55\% & \textbf{1.29} & \textbf{3.92\%} \\
        \cline{1-6}

        \multirow{3}{*}{Claude Opus~4.6}
        & LLM-Direct & 8.08 & 95.90\% & 1.86 & 35.58\% \\
        & AutoUAT & 22.08 & \textbf{98.60\%} & 5.32 & 32.86\% \\
        & \textbf{Proposed} & \textbf{4.18} & 85.65\% & \textbf{1.29} & \textbf{14.71\%} \\
        \cline{1-6}

        \multirow{3}{*}{\textbf{Across LLMs}}
        & LLM-Direct & 10.07 & 96.50\% & 2.76 & 29.32\% \\
        & AutoUAT & 22.59 & \textbf{98.03\%} & 5.59 & 31.18\% \\
        & \textbf{Proposed} & \textbf{4.52} & 88.20\% & \textbf{1.44} & \textbf{6.94\%} \\
        \hline
    \end{tabular}
\end{table}

Table~\ref{tab:rq1_results} summarizes the average results of the three test generation methods across the 60 user stories and the three generation models. 
The proposed approach generates substantially fewer test cases than both baselines, and it achieves substantially lower test-case fragmentation and requirement-unsupported rates, although its reference-test coverage is lower than that of the baselines.

To examine whether these differences are consistent across user stories, we further perform paired statistical comparisons. 
Table~\ref{tab:rq1_stats} reports 18 comparisons, corresponding to three generation models, three quality metrics, and two baselines. 
Each comparison uses the same 60 user stories for the two methods. 
For each metric, we orient the values so that larger values indicate better outcomes (RTC directly; FF and RUR negated), and we then compare the two methods story by story. 
$B/T/W$ reports the number of user stories on which the proposed approach performs better than, ties with, or performs worse than the corresponding baseline \cite{sarro2018linear}; these three counts sum to 60 and describe how the difference is distributed across user stories. 
We also report the pooled Vargha--Delaney effect size $\hat{A}_{12}$~\cite{vargha2000critique}: values above 0.50 indicate that the proposed approach tends to perform
better, whereas values below 0.50 indicate the opposite. 
Finally, $p_{\mathrm{Holm}}$ denotes the Holm-adjusted $p$-value from the two-sided paired Wilcoxon signed-rank test~\cite{wilcoxon1945individual}, with the adjustment applied jointly across all 18 comparisons~\cite{holm1979simple}.

\begin{table}[t]
    \centering
    \setlength{\tabcolsep}{2.8pt}
    \caption{Paired Statistical Comparisons of the Proposed Approach Against Baselines.}
    \label{tab:rq1_stats}
    \footnotesize
    \begin{tabular}{l|l|
        >{\centering\arraybackslash}p{16mm}|
        >{\centering\arraybackslash}p{13mm}|
        >{\centering\arraybackslash}p{16mm}|
        >{\centering\arraybackslash}p{16mm}|
        >{\centering\arraybackslash}p{13mm}|
        >{\centering\arraybackslash}p{16mm}}
        
        \hline
        & & \multicolumn{3}{c|}{\textbf{Proposed vs. AutoUAT}}
          & \multicolumn{3}{c}{\textbf{Proposed vs. LLM-Direct}} \\
        
        \cline{3-8}
        
        \textbf{Generation Model} & \textbf{Metric}
        & \textbf{$B/T/W$}
        & $\hat{A}_{12}$
        & $p_{\mathrm{Holm}}$
        & \textbf{$B/T/W$}
        & $\hat{A}_{12}$
        & $p_{\mathrm{Holm}}$ \\
        
        \hline
        
        \multirow{3}{*}{GPT-5.5}
        & RTC
        & 0/46/14 & 0.397 & $3.8{\times}10^{-3}$
        & 2/46/12 & 0.436 & $2.6{\times}10^{-2}$ \\
        
        & FF
        & 58/1/1 & 0.950 & $4.5{\times}10^{-10}$
        & 47/3/10 & 0.799 & $2.0{\times}10^{-7}$ \\
        
        & RUR
        & 53/4/3 & 0.922 & $4.0{\times}10^{-9}$
        & 42/14/4 & 0.817 & $2.7{\times}10^{-6}$ \\
        
        \cline{1-8}
        
        \multirow{3}{*}{Kimi~K3}
        & RTC
        & 3/39/18 & 0.379 & $2.6{\times}10^{-2}$
        & 2/41/17 & 0.379 & $5.7{\times}10^{-3}$ \\
        
        & FF
        & 58/1/1 & 0.955 & $4.8{\times}10^{-10}$
        & 56/3/1 & 0.884 & $1.3{\times}10^{-9}$ \\
        
        & RUR
        & 54/2/4 & 0.917 & $2.8{\times}10^{-8}$
        & 56/1/3 & 0.941 & $5.0{\times}10^{-9}$ \\
        
        \cline{1-8}
        
        \multirow{3}{*}{Claude Opus~4.6}
        & RTC
        & 0/39/21 & 0.335 & $3.3{\times}10^{-4}$
        & 2/37/21 & 0.369 & $1.8{\times}10^{-3}$ \\
        
        & FF
        & 58/2/0 & 0.973 & $5.4{\times}10^{-10}$
        & 36/13/11 & 0.720 & $6.1{\times}10^{-5}$ \\
        
        & RUR
        & 45/0/15 & 0.753 & $2.0{\times}10^{-4}$
        & 49/4/7 & 0.800 & $9.8{\times}10^{-8}$ \\
        
        \hline
    \end{tabular}
\end{table}

For RTC, the proposed approach has lower aggregate values than both baselines. 
The $\hat{A}_{12}$ values range from 0.335 to 0.436 and are below 0.50 in all six comparisons, indicating that the baselines tend to achieve higher RTC. 
The $B/T/W$ counts show that the two approaches tie on RTC for 37--46 of the 60 user stories, while the proposed approach performs worse on 12--21 stories and better on at most three. 
The RTC difference is therefore concentrated in a subset of user stories rather than occurring across most of them. 
All six RTC comparisons remain statistically significant after Holm adjustment, with $p_{\mathrm{Holm}}$ ranging from $3.3\times10^{-4}$ to $2.6\times10^{-2}$; these are the largest adjusted $p$-values among the 18 comparisons, yet they remain below 0.05.

For fragmentation, the proposed approach shows the opposite pattern. 
Its $\hat{A}_{12}$ values range from 0.720 to 0.973, consistently exceeding 0.50 across all six comparisons. 
The proposed approach performs better on 36--58 of the 60 user stories, with at most 11 losses, and the results are consistent across all three generation models and both baselines. 
Requirement grounding shows a similar pattern: 
$\hat{A}_{12}$ ranges from 0.753 to 0.941, also consistently exceeding 0.50, and the proposed approach performs better on 42--56 of the 60 user stories. 
All 12 comparisons for fragmentation and requirement grounding have $p_{\mathrm{Holm}}\leq2.0\times10^{-4}$.

We also examined supported-but-unmapped test cases as a supplementary diagnostic category. 
These cases accounted for only 1.9\% of all generated test cases, with proportions ranging from 1.0\% to 3.3\% across the nine model--method combinations. 
Manual review showed that they mainly reflected alternative flows omitted from the reference suites, composite scenarios, or differences in test-case granularity. 
In addition, a substantial subset of the AutoUAT cases in this category consisted of redundant variants or combinations of behaviors already covered elsewhere in the suite. 
We therefore report these cases separately rather than classifying them as incorrect, since failure to map to a reference test case does not imply that a test case is unsupported or incorrect, particularly given that the reference suites are not exhaustive.

\begin{tcolorbox}[breakable,colframe=black,colback=white,arc=0mm,left={1mm},top={1mm},bottom={1mm},right={1mm},boxrule={0.25mm}]
    \textit{\textbf{Summary of Answers to RQ1:}}
    The proposed approach reduces test-case fragmentation and requirement-unsupported behavior compared with both baselines, while achieving lower RTC.
    These overall trends are consistent across the three generation models. 
    However, the RTC differences are concentrated in a subset of user stories, whereas the reductions in fragmentation and requirement-unsupported behavior are observed across a larger proportion of user stories.   
\end{tcolorbox}

\subsection{Answer to RQ2: Output Stability}
\label{sec:RQ2}

\begin{figure}[t]
    \centering
    \includegraphics[width=\linewidth]{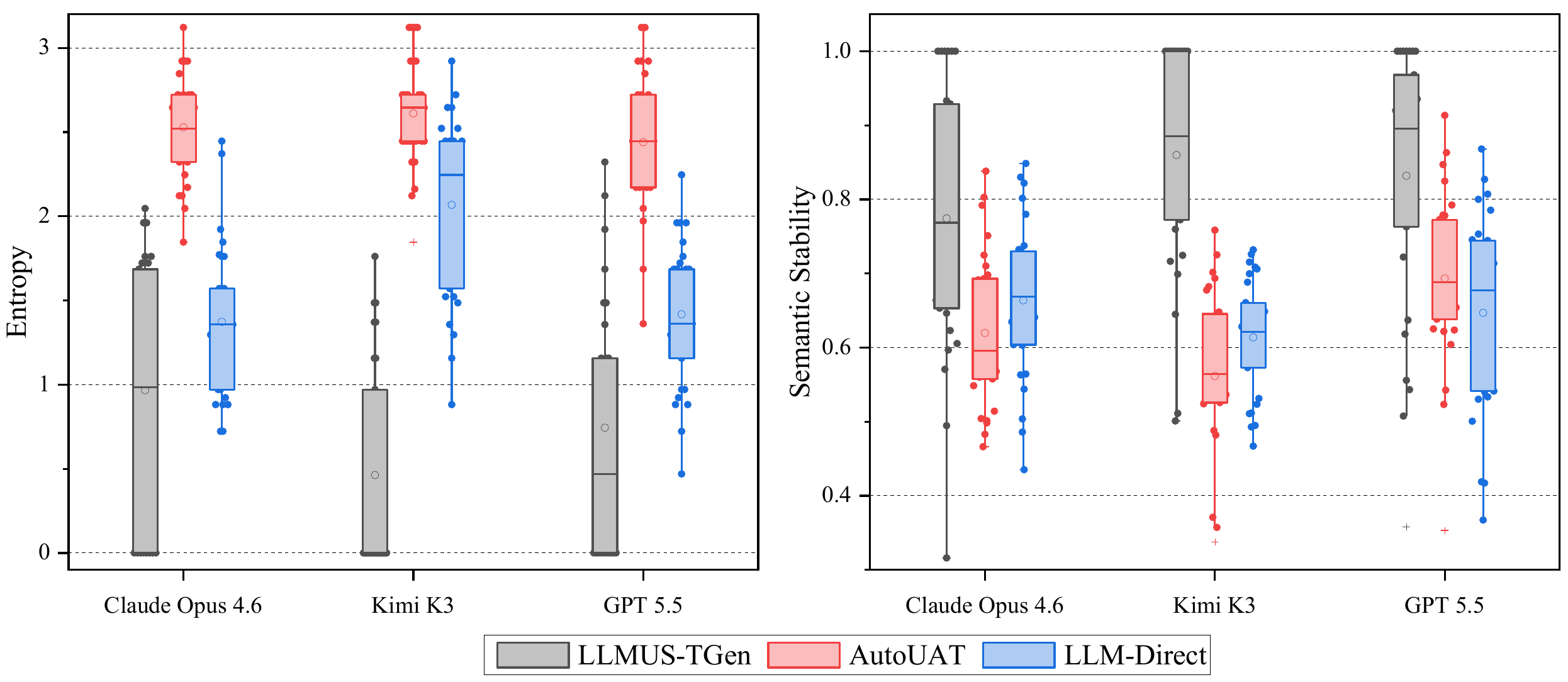}
    \caption{Per-user-story distributions of entropy and semantic stability.}
    \Description{Each point represents one user story; boxes show medians and
    interquartile ranges, with lower \(H\) and higher \(SS\) indicating greater
    stability.}
    \label{fig:rq2_stability}
\end{figure}

We assess output stability along the two dimensions defined in Section~\ref{sec:stability-metrics}: 
output-size stability and semantic stability. 
Output-size stability is characterized by the entropy \(H\), mode probability \(P_{\mathrm{mode}}\), and population standard deviation \(SD\) of the test-case count distribution. 
Semantic stability is measured by the semantic stability score \(SS\). 
The paired comparisons use \(H\) and \(SS\) as the output-size and semantic-stability measures, respectively, whereas \(P_{\mathrm{mode}}\) and \(SD\) provide additional descriptive context.
Table~\ref{tab:rq2_descriptive} first summarizes the two stability dimensions, 
Figure~\ref{fig:rq2_stability} shows the corresponding per-story distributions, 
and Table~\ref{tab:rq2_stats} reports the paired statistical comparisons. 

\begin{table}
    \centering
    \renewcommand{\arraystretch}{1.25}
    \setlength{\tabcolsep}{2mm}
    \caption{Descriptive Results for Output Stability Across Different Models and Methods.}
    \label{tab:rq2_descriptive}
    \footnotesize
    \begin{tabular}{l|l|rrr|c}
        \hline
        \multirow{2}*{\textbf{Model}}
        & \multirow{2}*{\textbf{Method}}
        & \multicolumn{3}{c|}{\textbf{Output-size Stability}}
        & \multirow{2}*{\textbf{Semantic Stability}} \\
        \cline{3-5}
        & & \(H\downarrow\) & \(P_{\mathrm{mode}}\uparrow\) (\%) & \(SD\downarrow\) & \\
        \hline

        \multirow{3}{*}{GPT-5.5}
        & LLM-Direct & 1.395 & 57.0 & 1.162 & 0.647 \\
        & AutoUAT & 2.439 & 28.3 & 2.604 & 0.693 \\
        & \TGen\/ & \textbf{0.744} & \textbf{78.3} & \textbf{0.513} & \textbf{0.832} \\
        \cline{1-6}

        \multirow{3}{*}{Kimi~K3}
        & LLM-Direct & 2.067 & 39.7 & 1.907 & 0.614 \\
        & AutoUAT & 2.610 & 27.7 & 4.118 & 0.562 \\
        & \TGen\/ & \textbf{0.462} & \textbf{86.3} & \textbf{0.393} & \textbf{0.860} \\
        \cline{1-6}

        \multirow{3}{*}{Claude Opus~4.6}
        & LLM-Direct & 1.373 & 58.3 & 1.050 & 0.664 \\
        & AutoUAT & 2.528 & 29.3 & 2.740 & 0.620 \\
        & \TGen\/ & \textbf{0.966} & \textbf{71.7} & \textbf{0.703} & \textbf{0.774} \\
        \hline
    \end{tabular}
\end{table}

Table~\ref{tab:rq2_descriptive} reports the mean values of the stability measures across 30 user stories.
For output-size stability, all three generation models show the same ordering in mean entropy \(H\):
AutoUAT has the highest values, followed by LLM-Direct, whereas \TGen\/ has the lowest.
Specifically, \TGen\/ achieves mean \(H\) values ranging from 0.462 to 0.966 bits, compared with 1.373 to 2.610 bits for the two baselines.
The two additional descriptive measures show the same pattern:
\TGen\/ has the highest mean mode probability, ranging from 71.7\% to 86.3\%, and the lowest mean population standard deviation, ranging from 0.393 to 0.703.
These results indicate that \TGen\/ produces more concentrated test-case count distributions across repeated executions.

For semantic stability, \TGen\/ also achieves the highest mean \(SS\) under all three generation models, with values ranging from 0.774 to 0.860, compared with 0.562 to 0.693 for the two baselines.
This indicates that the test suites generated by \TGen\/ are more consistent in their semantic content across repeated executions under the evaluated settings.
Overall, the descriptive results show that \TGen\/ achieves greater output-size stability and higher semantic stability than both baselines across all three generation models.

Figure~\ref{fig:rq2_stability} presents the distributions of \(H\) and \(SS\), grouped by generation model and method. Each point represents one user story, and each box summarizes the median and interquartile range of the 30 story-level values for one method under one generation model. 
Whereas Table~\ref{tab:rq2_descriptive} reports the mean values, the figure reveals between-story variation and overlap among methods.
For \(H\), \TGen{} generally has lower values than the baselines, with some user stories achieving \(H=0\). 
For \(SS\), \TGen{} generally achieves higher values, although the distributions overlap and some stories have substantially lower scores. 
Overall, the figure shows that the stability advantage of \TGen{} holds across the three generation models, despite variation among individual user stories.

To assess whether the observed differences are consistent across user stories, we perform paired statistical comparisons.
Table~\ref{tab:rq2_stats} reports 12 comparisons, corresponding to three generation models, two confirmatory measures (\(H\) and \(SS\)), and two baselines. 
Each comparison uses the same 30 user stories for both methods.

For the comparisons, we transform \(H\) to \(-H\) while retaining \(SS\), so that larger values indicate greater stability. 
We then compare the methods on each user story. 
\(B/T/W\) reports the numbers of user stories on which \TGen{} performs better than, ties with, or performs worse than the baseline, respectively; the three counts sum to 30~\cite{sarro2018linear}.
The pooled Vargha--Delaney effect size \(\hat A_{12}\)~\cite{vargha2000critique} is computed from the two marginal distributions of the 30 oriented story-level values. 
It estimates the probability that a randomly selected value from \TGen\/ exceeds a randomly selected value from the baseline, with ties counted as half. 
Values above 0.50 favour \TGen\/, whereas values below 0.50 favour the baseline. 
Unlike \(B/T/W\), \(\hat A_{12}\) does not account for the pairing between user stories and does not represent the proportion of paired stories on which \TGen{} performs better. 
Finally, \(p_{\mathrm{Holm}}\) denotes the Holm-adjusted \(p\)-value from the two-sided paired Wilcoxon signed-rank test~\cite{wilcoxon1945individual}, with the adjustment applied jointly across all 12 comparisons~\cite{holm1979simple}.

For output-size stability, \TGen\/ has lower \(H\) on 19--30 of the 30 user stories across the six comparisons, with \(\hat A_{12}\) values ranging from 0.646 to 1.000. 
All six comparisons remain significant after Holm adjustment (\(p_{\mathrm{Holm}}\leq7.6\times10^{-3}\)).
The weakest output-size comparison is against LLM-Direct under Claude, where \TGen{} has lower \(H\) on 19 stories and higher \(H\) on 11 (\(\hat A_{12}=0.646\)).

For semantic stability, all six comparisons favour \TGen\/, with \(\hat A_{12}\) values ranging from 0.709 to 0.930. 
\TGen\/ has higher \(SS\) on 22--29 of the 30 user stories, and all six comparisons remain significant after Holm adjustment. 
Among these comparisons, those under Kimi show the strongest effects: \TGen{} has higher \(SS\) than each baseline on 29 of the 30 user stories, with \(\hat A_{12}=0.930\) against AutoUAT and 0.919 against LLM-Direct. 
Overall, the paired comparisons provide statistical support for the stability advantage of \TGen\/, while the \(B/T/W\) counts also show that the magnitude and direction of the differences vary across user stories.

\begin{table}[t]
    \centering
    \setlength{\tabcolsep}{2.8pt}
    \caption{Paired Statistical Comparisons of Output Stability of the Proposed Approach Against Baselines. }
    \label{tab:rq2_stats}
    \footnotesize
    \begin{tabular}{l|l|
        >{\centering\arraybackslash}p{16mm}|
        >{\centering\arraybackslash}p{13mm}|
        >{\centering\arraybackslash}p{16mm}|
        >{\centering\arraybackslash}p{16mm}|
        >{\centering\arraybackslash}p{13mm}|
        >{\centering\arraybackslash}p{16mm}}

        \hline
        & & \multicolumn{3}{c|}{\textbf{Proposed vs. AutoUAT}}
          & \multicolumn{3}{c}{\textbf{Proposed vs. LLM-Direct}} \\

        \cline{3-8}

        \textbf{Generation Model} & \textbf{Metric}
        & \textbf{$B/T/W$}
        & $\hat{A}_{12}$
        & $p_{\mathrm{Holm}}$
        & \textbf{$B/T/W$}
        & $\hat{A}_{12}$
        & $p_{\mathrm{Holm}}$ \\

        \hline

        \multirow{2}{*}{GPT-5.5}
        & H
        & 30/0/0 & 0.978 & $2.2{\times}10^{-8}$
        & 22/3/5 & 0.783 & $2.1{\times}10^{-3}$ \\

        & SS
        & 22/0/8 & 0.773 & $6.6{\times}10^{-3}$
        & 23/0/7 & 0.817 & $2.3{\times}10^{-3}$ \\

        \cline{1-8}

        \multirow{2}{*}{Kimi~K3}
        & H
        & 30/0/0 & 1.000 & $2.2{\times}10^{-8}$
        & 30/0/0 & 0.966 & $2.2{\times}10^{-8}$ \\

        & SS
        & 29/0/1 & 0.930 & $3.0{\times}10^{-8}$
        & 29/0/1 & 0.919 & $9.1{\times}10^{-8}$ \\

        \cline{1-8}

        \multirow{2}{*}{Claude Opus~4.6}
        & H
        & 30/0/0 & 0.996 & $2.2{\times}10^{-8}$
        & 19/0/11 & 0.646 & $7.6{\times}10^{-3}$ \\

        & SS
        & 22/0/8 & 0.792 & $5.4{\times}10^{-3}$
        & 23/0/7 & 0.709 & $6.6{\times}10^{-3}$ \\

        \hline

    \end{tabular}
\end{table}

Although \TGen\/ achieves an overall stability advantage, some run-to-run variation remains for a small number of user stories.
Nevertheless, most story-level comparisons favour \TGen{}, and all 12 paired comparisons remain significant after Holm adjustment.
This pattern is consistent with the RQ1 finding that the baselines generate more fragmented test cases and produce higher rates of requirement-unsupported test cases. 
Inspection of the execution logs suggests that the residual variation in \TGen\/mainly reflects differences in generating fragmented and requirement-unsupported test cases across repeated runs. 
Such cases may appear in some runs but not others, leading to variations in the generated test suites.
These results should also be interpreted in the context of the differences in test-suite size across methods. 
As shown in RQ1, \TGen\/ generates substantially fewer test cases than the two baselines. 
This difference may affect the values of the two stability measures.

\begin{tcolorbox}[breakable,colframe=black,colback=white,arc=0mm,
    left={1mm},top={1mm},bottom={1mm},right={1mm},boxrule={0.25mm}]
    \textit{\textbf{Summary of the Answer to RQ2:}}
    \TGen\/ achieves greater output size and semantic stability, as measured by \(H\) and \(SS\), respectively, than both baselines across all three generation models. 
	All 12 paired comparisons remain significant after Holm adjustment. 
	This finding complements the RQ1 results, which show that the baselines generate more fragmented test suites and more requirement-unsupported behaviors.  
	Nevertheless, \TGen\/ does not eliminate run-to-run variation, but substantially reduces it compared with the baselines.
\end{tcolorbox}

\subsection{Answer to RQ3: Generation Cost and Time
\label{sec:RQ3}}

To compare the generation cost of different methods across models, we additionally record the number of LLM calls, token consumption, and generation time for each user story. 
Table~\ref{tab:rq3_cost_time} summarises these measurements for nine model--method combinations. 
Each row corresponds to one combination and is computed from the same 60 user stories.
The first two columns identify the generation model and method.
\textit{Calls/story} is the mean number of LLM calls required for one user story. 
\textit{Tokens/story} is the mean number of prompt and completion tokens consumed by those calls. 
\textit{Generation time} reports the median elapsed time per user story, with the interquartile range in brackets. 
For \TGen\/, all reported values include validation-triggered retries and path-specific test case generation.

\begin{table}[t]
    \centering
    \setlength{\tabcolsep}{2.8pt}
    \caption{Generation cost and time of the proposed approach against baselines.}
    \label{tab:rq3_cost_time}
    \footnotesize
    \begin{tabular}{l|l|
        >{\centering\arraybackslash}p{18mm}|
        >{\centering\arraybackslash}p{20mm}|
        >{\centering\arraybackslash}p{32mm}}

        \hline
        \textbf{Generation Model} & \textbf{Method}
        & \textbf{Calls/Story}
        & \textbf{Tokens/Story}
        & \textbf{Generation Time (s)} \\

        \hline

        \multirow{3}{*}{GPT-5.5}
        & LLM-Direct
        & 1.00 & 2,749 & 17.70 [16.22,\,21.59] \\

        & AutoUAT
        & 1.00 & 2,682 & 19.47 [16.86,\,23.48] \\

        & \textbf{LLMUS-TGen}
        & 4.18 & 6,447 & 18.97 [16.43,\,22.85] \\

        \cline{1-5}

        \multirow{3}{*}{Kimi~K3}
        & LLM-Direct
        & 1.00 & 3,697 & 85.34 [74.75,\,96.28] \\

        & AutoUAT
        & 1.00 & 4,160 & 84.54 [74.62,\,113.58] \\

        & \textbf{LLMUS-TGen}
        & 4.20 & 9,401 & 123.62 [87.54,\,201.80] \\

        \cline{1-5}

        \multirow{3}{*}{Claude Opus~4.6}
        & LLM-Direct
        & 1.00 & 2,483 & 27.84 [23.32,\,34.23] \\

        & AutoUAT
        & 1.00 & 2,545 & 26.81 [24.15,\,35.36] \\

        & \textbf{LLMUS-TGen}
        & 4.73 & 6,942 & 18.47 [14.80,\,23.64] \\

        \hline

    \end{tabular}
\end{table}

Table~\ref{tab:rq3_cost_time} reports generation cost and time for the nine model--method combinations. 
As shown, \TGen\/ requires 4.18--4.73 LLM calls per user story, whereas both baselines complete generation in a single call for every retained execution.
This difference follows from the workflow structure: Each baseline generates the complete test suite in a single request, whereas \TGen\/ first generates structured use cases and then issues separate test-generation requests for the extracted execution paths.
Retries contribute only a small number of additional calls.

Token consumption follows a similar pattern. 
Under GPT-5.5, \TGen\/ consumes 6,447 tokens per story, compared with 2,682 for AutoUAT and 2,749 for LLM-Direct. 
Under Kimi~K3, the corresponding values are 9,401, 3,697, and 4,160. 
Under Claude Opus~4.6, \TGen\/ consumes 6,942 tokens per story, compared with 2,545 and 2,483 for the two baselines. 
Thus, for each generation model, \TGen\/ consumes approximately 2.3--2.8 times as many tokens per user story as the baselines.
Kimi~K3 exhibits the highest token consumption across all three methods.
Retries account for only a small portion of the additional LLM calls. 
Only 7 of the 180 model--story executions required at least one retry, resulting in 10 additional use-case generation calls. 
These calls account for only 1.3\% of all LLM calls made by \TGen\/ and are included in the reported token and time measurements.
No retries occurred during path-specific test case generation. 
These results confirm that retries contribute little to the additional call volume, which mainly arises from the intermediate use-case modeling and path-specific test case generation stages.

Generation time varies across models. 
Under GPT-5.5, the median generation time of \TGen\/ is 18.97s, compared with 17.70s for LLM-Direct and 19.47s for AutoUAT. 
Under Kimi~K3, \TGen\/ has a higher median time of 123.62s, compared with 85.34s and 84.54s for the two baselines. 
Under Claude Opus~4.6, the median time of \TGen\/ is 18.47s, compared with 27.84s for LLM-Direct and 26.81s for AutoUAT.
The results under GPT-5.5 and Claude Opus~4.6 show that additional calls and token consumption do not necessarily lead to longer generation time. 
This is consistent with parallel path-level generation, in which independent paths can be processed concurrently. 
Consequently, \TGen\/ can perform more aggregate work without a proportional increase in elapsed time.

Overall, \TGen\/ incurs higher upstream generation costs, requiring more LLM calls and approximately 2.3--2.8 times as many tokens as the baselines, while its generation time varies across models rather than increasing uniformly.
These results should be interpreted alongside the test-suite quality and output stability results in Sections~\ref{sec:rq1} and~\ref{sec:RQ2}. 
Compared with the baselines, \TGen\/ generates fewer test cases, with lower fragmentation and fewer requirement-unsupported behaviors, and achieves higher output stability across repeated executions. 
Overall, \TGen\/ trades higher upstream generation cost for more compact and stable test suites with fewer requirement-unsupported behaviors, which may reduce the effort required for subsequent manual inspection and reconciliation. 
However, this study did not directly measure human review time.

\begin{tcolorbox}[breakable,colframe=black,colback=white,arc=0mm,
    left={1mm},top={1mm},bottom={1mm},right={1mm},boxrule={0.25mm}]
    \textit{\textbf{Summary of the Answer to RQ3:}}
    \TGen\/ incurs higher generation costs in terms of LLM calls and token consumption, whereas its generation time is model-dependent rather than uniformly higher.
    These additional costs are accompanied by more compact test suites with lower fragmentation, fewer requirement-unsupported behaviors, and higher output stability, which may reduce the effort required for downstream manual review. 
\end{tcolorbox}

\subsection{Threats to Validity}
\label{sec:threats}
Several factors may affect the validity and generalizability of our findings. 
This section discusses these threats and the measures taken to mitigate them.

\textit{Construct validity.}
The RQ1 metrics (RTC, FF, and RUR) assess different aspects of test-suite quality through semantic judgments, but do not directly measure fault-detection effectiveness. 
These judgments are provided by a single LLM judge, \textit{Gemini~3.8 Flash}, which may introduce evaluation bias.
To mitigate this risk, the evaluation rubric was reviewed by test experts and calibrated before the evaluation. 
The judge was configured with a temperature of 0, and all methods were assessed using the same frozen rubric and judge configuration to maintain a consistent evaluation across methods. 
Thus, the results support comparisons among the three methods under this evaluation protocol, but should not be taken as absolute measures of test-suite quality.

For RQ2, we assess generation stability from two perspectives: output-size stability and semantic stability. 
However, there is no widely accepted standard for evaluating the stability of LLM-generated test cases, and these two measures may not capture all aspects of generation consistency.
In particular, semantic stability depends on the cosine similarity threshold, which is set to 0.7 based on our prior studies. 
Different threshold values may lead to different test-case matching results and thus affect the measured semantic stability.

\textit{Internal validity.}
All methods were evaluated using the same generation inputs within each model condition. 
However, the RQ2 results show that none of the LLM-based methods produce fully consistent outputs across repeated executions, even with fixed generation settings. 
This variation may affect the measured results.
In addition, model-specific configurations may influence generation behavior. 
For example, the reasoning-effort setting of \textit{Kimi~K3} was not independently controlled and may affect its token consumption and generation time.
Therefore, cross-model differences may reflect both the generation methods and model-specific configurations.

The measured generation time may vary with network conditions and API load.

\textit{External validity.}
The evaluation uses 60 user stories from six application domains, but the dataset does not cover the full diversity of industrial requirements. 
In particular, the dataset primarily consists of requirements with sufficiently clear behavioral expectations. 
User stories containing substantial ambiguity or subjective usability expectations, such as vague descriptions of page clarity or user-friendliness, were not selected for the evaluation. 
A broader dataset covering more domains and a wider range of requirement characteristics is needed to further assess the generalizability of the approach.

\section{Discussion
\label{sec:discussion}}
This section discusses the strengths and limitations of \TGen\/ for generating test cases from user stories, across six multi-domain datasets, using multiple evaluation metrics.

\subsection{Strengths}

\subsubsection{Requirement-Constrained Generation and Output Stability}

\TGen\/ constrains test generation to explicitly modeled requirement behaviors. 
Direct generation from user stories can lead LLMs to expand the scenario scope by introducing behaviors that appear plausible but are not sufficiently supported by the requirements. 
Such generation may also split a coherent business scenario into multiple small test cases, separating steps that belong to the same business process. 
These issues can affect both scenario scope and test-case granularity.
In contrast, \TGen\/ introduces use cases as an intermediate representation and derives test cases from explicitly modeled execution paths. 
By restricting generation to these paths, the approach limits unconstrained scenario expansion and helps maintain the behavioral context of each test case. 
The RQ2 results are consistent with this constrained workflow yielding more stable test suites across repeated executions.

\subsubsection{Use-Case Decomposition and Focused Test Objectives}

A user story may describe multiple business functions or behavioral objectives within a single requirement. 
Without decomposing the story into individual use cases, generated test cases may span multiple business functions, resulting in lengthy test cases with multiple validation objectives. 
\TGen\/ addresses this issue by decomposing a user story into individual use cases before behavioral modeling and test generation. 
Each use case captures a specific business scenario.
Its execution paths then guide the generation of test cases with focused validation objectives.

\subsubsection{Requirement Traceability}

\TGen\/ supports traceability between generated test cases, their source use cases, and the user story associated with their ACs.
Use-case steps are designed to include references to relevant ACs, while the CFG and derived execution paths preserve the behavioral steps used for test generation. 
These intermediate artifacts allow reviewers to efficiently trace generated test cases back to their source requirements. 

\subsection{Limitations}

\subsubsection{Coverage Breadth versus Compactness}

The RQ1 results reveal a trade-off between RTC and the compactness of generated test suites. 
\TGen\/ produces fewer and more focused test cases than the baselines but achieves lower RTC.
Because test generation is restricted to behaviors represented in the use cases and their execution paths, \TGen\/ may not generate every scenario included in the reference suites. 
The same workflow also exhibits lower FF and a lower RUR, but may leave some reference scenarios unmapped. 
The reference test suites serve as evaluation anchors rather than exhaustive ground truth.
Thus, RTC measures alignment with the manually designed suites, not complete requirement coverage. 
Nevertheless, the lower RTC remains a limitation, indicating that \TGen\/ may miss relevant scenarios represented in the reference suites.

\subsubsection{Limits of Use-Case Validation}

The validation mechanism in \TGen\/ checks the structural properties of generated use cases, including required sections, step numbering, action--response formats, and alternative-flow references. 
It also reports missing AC references as warnings. 
These checks help ensure conformity to the specified structure but do not guarantee semantic correctness: 
A use case may still misinterpret ACs or omit a relevant behavior.

The subsequent test-generation stage receives the original user story, ACs, and derived execution path, providing additional semantic context that may help the LLM address local ambiguities. 
However, test cases are constrained to behaviors represented in the path. 
Consequently, this stage cannot reliably recover behaviors that are absent from the derived paths. 
Human review remains necessary, and extending validation to assess semantic consistency and AC coverage is an important direction for future work.

\subsubsection{Generation Cost and Time}

\TGen\/ incurs additional generation overhead due to its intermediate modeling stages. 
RQ3 shows that it requires 4.18--4.73 LLM calls and 2.3--2.8 times as many tokens per user story as the baselines. 
This overhead mainly comes from use-case generation and path-specific test generation, while validation-triggered retries account for only a small portion of the additional calls. 
The number of generation interactions also depends on the number of extracted paths, so user stories yielding more paths may incur higher overhead. 
However, measured wall-clock time is not uniformly higher because independent paths can be processed in parallel.

This overhead may be an acceptable trade-off when reductions in FF and RUR, greater output stability, and the traceability provided by the workflow outweigh lower RTC and the additional generation overhead for a given project.

\section{Conclusion and Future Work
\label{sec:conclusion}}
This paper presented \TGen\/, an LLM-assisted approach for generating abstract functional test cases from user stories and acceptance criteria.
Rather than generating test suites directly with an LLM, \TGen\/ decomposes the process into three stages: 
(1) transforming requirements into structured use cases through LLM-based requirement analysis and rule-based validation;
(2) deriving control-flow graphs and execution paths through deterministic behavioral modeling; 
and (3) generating test cases for individual paths using an LLM.
Averaged across the three evaluated LLMs, \TGen\/ generated 4.52 test cases per user story, compared with 10.07--22.59 for the evaluated baselines. 
Its mean FF was 1.44, compared with 2.76--5.59, and its mean RUR was 6.94\%, compared with 29.32--31.18\%. 
\TGen\/ also exhibited greater output stability across repeated executions for all three evaluated LLMs.
These benefits came at the cost of lower mean RTC (88.20\%, 8.2--9.7 percentage points below the baselines) and greater LLM usage, with more calls and 2.3--2.8 times the token consumption of the baselines.
Overall, \TGen\/ is particularly suitable for projects that prioritize compact and stable test suites with strong requirement support over maximal reference-test coverage and low generation cost.

Future work will extend \TGen\/ to real-world enterprise software projects, expanding its capabilities from abstract test case generation to executable test-script generation. 
This will involve mapping generated test steps to corresponding user interface interactions or Web API calls, providing concrete test data, and executing the resulting scripts against the associated systems under test. 
These extensions will enable us to evaluate script executability and fault-detection effectiveness, while investigating whether system interface information and concrete test data can reveal additional test conditions and support the generation of new test cases, thereby potentially improving reference-test coverage.

\section*{Acknowledgment}
This work in this paper was partly supported by the Science and Technology Development Fund of Macau, Macao SAR (Grant Nos. 0021/2023/RIA1 and 0069/2025/RIB2).

\bibliographystyle{ACM-Reference-Format}
\bibliography{US_UC_TGen_ref}

\end{document}